\documentclass{birkjour}
\usepackage{latexsym, enumerate, imakeidx,mathrsfs, color,amscd,amsmath,amsfonts,amssymb,geometry,color,amsthm, float}
\usepackage[english]{minitoc}
\usepackage[bookmarksnumbered, colorlinks, plainpages]{hyperref}
\hypersetup{colorlinks=true,linkcolor=black, anchorcolor=green, citecolor=cyan, urlcolor=red, filecolor=magenta, pdftoolbar=true}

\newtheorem{theorem}{Theorem}[section]

\newtheorem{corollary}[theorem]{Corollary}
\theoremstyle{definition}

\newtheorem{example}[theorem]{Example}

\theoremstyle{remark}

\numberwithin{equation}{section}

\begin{document}

\title[]{Entropy Inequalities and Saturations}

%----------Author 1
\author[\textcolor{blue}{L. Zhang}]{\textcolor{blue}{Lin Zhang}}

\address{
School of Mathematical Sciences\\
    Hangzhou Dianzi University\\
    Hangzhou 310018\\
    China}
\email{godyalin@163.com}

%====Author2
\author[\textcolor{blue}{M. Lai}]{\textcolor{blue}{Mengxin Lai}}
\address{School of Mathematical Sciences\\
    Hangzhou Dianzi University\\
    Hangzhou 310018\\
    China}
\email{laimx1105@163.com}

%---------------------------------------------------------------------

\begin{abstract}
Entropy inequalities are basic consistency conditions for quantum
states, but their equality cases contain substantially more
information than the inequalities alone. This paper gives a
self-contained finite-dimensional account of subadditivity, the
Araki-Lieb triangle inequality, strong subadditivity, and
monotonicity of quantum relative entropy, with particular emphasis
on the states and channels that saturate them. Subadditivity is
saturated precisely by product states. Equality in the Araki-Lieb
inequality is equivalent to a one-sided purification structure.
Equality in strong subadditivity is characterized in three
complementary ways: reversibility under a partial trace, exact
recovery by the Petz map, and a direct-sum tensor-product
decomposition of the conditioning system. We also explain what
remains true under approximate saturation, including
fidelity-of-recovery bounds and their limitations.

The analytic part of the paper revisits continuity of entropy
through the scalar function $\eta(x)=-x\log x$. Its exact modulus on
$[0,1]$, a sharp square-root envelope, and the two real branches of
the Lambert $W$ function are used to separate exact inversion
statements from dimension-dependent continuity bounds. The final
section applies the equality criteria to the Holevo bound, quantum
error correction, squashed entanglement, thermodynamic
reversibility, multipartite Markov conditions, and quantum many-body
systems. Throughout, logarithms are natural, support conditions are
stated explicitly, and citations are placed with the results they
substantiate.
\end{abstract}

%%% ----------------------------------------------------------------------
\maketitle
%%% ----------------------------------------------------------------------

\newpage 

%===================================================%
\section{Introduction}\label{sec:introduction}%1
%===================================================%

\subsection{Why equality matters}%1.1

The von Neumann entropy $S(\rho)=-\mathrm{Tr}[\rho\log\rho]$
quantifies the mixedness of a quantum state and, through its
conditional and relative forms, constrains compression,
communication, correlation, and irreversibility. Its importance does
not come from a single formula. It comes from a calculus of
inequalities that survives the passage from commuting probability
distributions to noncommuting density operators.

For many purposes, the numerical inequality is only the first layer.
The equality case identifies the mechanism by which no information
is lost. Equality in subadditivity means that two systems are
independent. Equality in the Araki--Lieb inequality means that one
subsystem contains a tensor factor that purifies the other. Equality
in strong subadditivity means that the conditioning system contains
enough information to reconstruct either outer system from the
appropriate marginal. These are structural statements, not merely
extremal values.

The central defect quantity is the conditional mutual information
\begin{equation*}
I(A:C|B)_\rho :=S(AB)_\rho+S(BC)_\rho-S(B)_\rho-S(ABC)_\rho.
\end{equation*}
Strong subadditivity is the assertion $I(A:C| B)_\rho\geqslant0$. Its
saturation, $I(A:C| B)_\rho=0$, is equivalent to exact
recoverability and to the finite-dimensional quantum Markov
decomposition. The same pattern reappears throughout quantum
information theory: an entropy defect is a relative-entropy loss,
equality is reversibility, and a small defect suggests approximate
recovery.

\subsection{Historical perspective}%1.2

The classical foundations go back to Shannon's entropy and mutual
information \cite{Shannon1948}. Early work on mean entropy in
statistical mechanics supplied part of the conceptual background for
the quantum problem \cite{RobinsonRuelle1967,LanfordRobinson1968}.
Araki and Lieb proved the triangle inequality for quantum entropy in
1970 \cite{ArakiLieb1970}. Lieb and Ruskai then established strong
subadditivity in 1973, first announcing the result in
\cite{LiebRuskai1973PRL} and giving a proof based on Lieb's
concavity theorem in \cite{LiebRuskai1973JMP,Lieb1973}.

Lindblad and Uhlmann placed entropy inequalities in the framework of
positive maps and relative-entropy monotonicity
\cite{Lindblad1975,Uhlmann1977}. Petz identified equality in data
processing with statistical sufficiency and constructed the
canonical recovery map \cite{Petz1986,Petz1988,Petz2003}. For strong
subadditivity, Hayden, Jozsa, Petz, and Winter obtained the complete
finite-dimensional direct-sum structure of all equality states
\cite{HaydenJozsaPetzWinter2004}, building on the operator-algebraic
sufficiency theory and a decomposition closely related to that of
Koashi and Imoto \cite{KoashiImoto2002}.

Approximate equality \cite{Sharma2015,Zhang2014,Zhang2016} became an operational topic after Fawzi and
Renner proved that small conditional mutual information guarantees
high-fidelity recovery \cite{FawziRenner2015}. Subsequent work
produced recovery maps depending only on the reference state and the
channel and connected them to multivariate trace inequalities
\cite{JungeRennerSutterWildeWinter2018,SutterBertaTomamichel2017}.
These results are powerful, but they do not identify a nearby exact
Markov state in a dimension-independent trace-norm sense; that
distinction will be maintained throughout.

\subsection{Scope and conventions}%1.3

All Hilbert spaces are finite-dimensional unless explicitly stated
otherwise. A state is a positive semidefinite, trace-one operator acting on the underlying Hilbert space.
Logarithms are natural, so entropies are measured in nats; division
by $\log2$ converts them to bits. For positive semidefinite $\rho$
and $\sigma$,
\begin{equation*}
D(\rho||\sigma)=\mathrm{Tr}[\rho(\log\rho-\log\sigma)],
\end{equation*}
when $\mathrm{supp}[\rho]\subseteq\mathrm{supp}[\sigma]$, and
$D(\rho||\sigma)=+\infty$ otherwise. Inverses and logarithms of
singular operators are always taken on their supports.

Section~\ref{sec:basic} develops the entropy inequalities and their
proofs. Section~\ref{sec:saturation} treats equality in
subadditivity, the Araki--Lieb inequality, data processing, and
strong subadditivity. Section~\ref{sec:applications} gives
applications, and Section~\ref{sec:conclusion} records limitations
and open directions.

%=============================================================================================%
\section{Basic properties of von Neumann entropy and proofs of the fundamental inequalities}
\label{sec:basic}%2
%=============================================================================================%

\subsection{States, channels, and support conventions}%2.1

For a finite-dimensional Hilbert space $\mathrm H$, let $\mathrm L(\mathcal H)$ be the
algebra of linear operators and let $\mathrm D(\mathcal H)$ be the set of density
operators. Every state has a spectral decomposition
\begin{equation*}
  \rho=\sum_i p_i|\psi_i\rangle\langle \psi_i|,
  \qquad p_i\geqslant0,
  \qquad \sum_i p_i=1.
  \label{eq:spectral-decomposition}
\end{equation*}
Functional calculus then defines $f(\rho)=\sum_i f(p_i)|\psi_i\rangle\langle \psi_i|$, with the convention
$0\ln0=0$.

For a bipartite state $\rho_{AB}$, the marginal on $A$ is
$\rho_A=\mathrm{Tr}_B[\rho_{AB}]$. A quantum channel
$\Phi:\mathrm L(\mathcal H_A)\to\mathrm L(\mathcal H_B)$ is completely positive and trace-preserving. Its dual map $\Phi^*$ of $\Phi$, with respect to Hilbert--Schmidt inner product, is determined by
\begin{equation*}
\mathrm{Tr}[\Phi(\boldsymbol{X})\boldsymbol{Y}]=\mathrm{Tr}[\boldsymbol{X}\Phi^*(\boldsymbol{Y})].
\end{equation*}
Every channel has a Stinespring representation 
\begin{equation}\label{eq:stinespring}
\Phi(\boldsymbol{X})=\mathrm{Tr}_E[\boldsymbol{VXV}^\dagger],
\end{equation}
for an isometry $\boldsymbol{V}:\mathcal H_A\to\mathcal H_B\otimes\mathcal H_E$ \cite{Stinespring1955,Watrous2018}.

The trace distance and root fidelity are
\begin{equation}\label{eq:distance-fidelity}
T(\rho,\sigma)=\tfrac12\|\rho-\sigma\|_1,\quad  F(\rho,\sigma)=\|\sqrt\rho\sqrt\sigma\|_1.
\end{equation}
With this convention, the Fuchs--van de Graaf inequalities read
\begin{equation}\label{eq:fvdg}
1-F(\rho,\sigma)\leqslant T(\rho,\sigma)  \leqslant\sqrt{1-F(\rho,\sigma)^2}.
\end{equation}
These inequalities and their equality examples are given in
\cite{FuchsVanDeGraaf1999}.

\subsection{Relative entropy, positivity, and variational formulas}%2.2

Relative entropy is the main engine behind the elementary entropy
inequalities. Its positivity is Klein's inequality.

\begin{theorem}[Klein's inequality]
For states $\rho$ and $\sigma$,
\begin{equation*}
D(\rho||\sigma)\geqslant0,
\end{equation*}
with equality if and only if $\rho=\sigma$.
\end{theorem}

\begin{proof}
Assume first that $\sigma$ is positive definite and diagonalize
$\rho=\sum_i p_i|i\rangle \langle i|$. Operator Jensen's inequality for
the operator-convex function $-\log t$ gives
\begin{equation*}
-\langle i|\log\sigma|i\rangle\geqslant-\log\langle i|\sigma|i\rangle.
\end{equation*}
Writing $q_i=\langle i|\sigma|i\rangle$ and applying the scalar log-sum
inequality,
\begin{equation*}
D(\rho||\sigma)  \geqslant\sum_i p_i\log\frac{p_i}{q_i}  \geqslant0.
\end{equation*}
Approximation by $\sigma+\varepsilon \mathbb I$ gives the singular case
under the support convention. Equality in Jensen forces the spectral
subspaces of $\rho$ to reduce $\sigma$, and equality in the scalar
relative entropy gives matching eigenvalues; hence $\rho=\sigma$.
The converse is immediate. See \cite{Wehrl1978,OhyaPetz2004} for
standard operator-theoretic treatments.
\end{proof}

For positive operators $\boldsymbol{P},\boldsymbol{Q}$ of possibly unequal trace, the
corrected form is
\begin{equation} \label{eq:klein-unnormalized}
\mathrm{Tr} [\boldsymbol{P}(\log \boldsymbol{P}-\log \boldsymbol{Q})]-\mathrm{Tr}[\boldsymbol{P}-\boldsymbol{Q}]\geqslant0. 
\end{equation}
The trace correction cannot be omitted.

The Gibbs variational principle states that, for Hermitian $\boldsymbol{K}$,
\begin{equation}
  \ln\mathrm{Tr}[e^{\boldsymbol{K}}]
  =\max_{\tau\in\mathrm D(\mathcal H)}\{\mathrm{Tr}[\tau \boldsymbol{K}]+S(\tau)\},
  \label{eq:gibbs-variational}
\end{equation}
with unique maximizer $\frac{e^{\boldsymbol{K}}}{\mathrm{Tr}[e^{\boldsymbol{K}}]}$. Consequently, for a state
$\sigma$ that is positive definite on the working support,
\begin{equation*}
D(\rho||\sigma)  =\sup_{\boldsymbol{H}=\boldsymbol{H}^\dagger}  \left\{\mathrm{Tr}[\rho \boldsymbol{H}]-\ln\mathrm{Tr}[\exp(\log(\sigma)+\boldsymbol{H})]\right\}.
\end{equation*}
Indeed, set $\boldsymbol{K}=\ln\sigma+\boldsymbol{H}$ in \eqref{eq:gibbs-variational};
equality is attained at $\boldsymbol{K}=\ln\rho$, or $\boldsymbol{H}=\ln\rho-\ln\sigma$, on
$\mathrm{supp}[\rho]$.

\subsection{Concavity and mixing}%2.3

For an ensemble $\{p_x,\rho_x\}$ with average
$\bar\rho=\sum_xp_x\rho_x$, define the Holevo quantity
\begin{equation}\label{eq:holevo-identity}
\chi(\{p_x,\rho_x\}) :=S(\bar\rho)-\sum_xp_xS(\rho_x)  =\sum_xp_xD(\rho_x||\bar\rho).
\end{equation}
Klein's inequality gives concavity of entropy:
\begin{equation*}
S\left(\sum_xp_x\rho_x\right)\geqslant\sum_xp_xS(\rho_x).
\end{equation*}
Equality holds exactly when all $\rho_x$ with $p_x>0$ are identical.
The complementary mixing bound is
\begin{equation}\label{eq:entropy-mixing-upper}
S\left(\sum_xp_x\rho_x\right)  \leqslant H(\boldsymbol{p})+\sum_xp_xS(\rho_x),
\end{equation}
where $H(\boldsymbol{p})$ is the Shannon entropy for the probability vector $\boldsymbol{p}=(p_x)_x$, and equality holds when the states with nonzero weights have
pairwise orthogonal supports. The lower bound is concavity, while
the upper bound is equivalent to $\chi\leqslant H(\boldsymbol{p})$ for the associated
classical-quantum state. Both follow naturally from the entropy
calculus for that state; see \cite{NielsenChuang2010,Watrous2018}.

\subsection{Scalar entropy continuity and Lambert \texorpdfstring{$W$}{W} function}%2.4

Let
\begin{equation*}
 \eta(x)=-x\log x,  \qquad x\in[0,1],  \qquad \eta(0)=0.
\end{equation*}
The function is concave, increases on $[0,\mathrm{e}^{-1}]$, decreases on
$[\mathrm{e}^{-1},1]$, and has maximum $\mathrm{e}^{-1}$. Its exact scalar modulus
has a particularly simple form.

\begin{theorem}[Exact scalar modulus]
For $a,b\in[0,1]$ and $c=\min(|a-b|,1-|a-b|)$,
\begin{equation}
  |\eta(a)-\eta(b)|\leqslant\eta(c).
  \label{eq:scalar-exact-modulus}
\end{equation}
The bound is sharp for every $c$, with equality at
$\{a,b\}=\{0,c\}$.
\end{theorem}

\begin{proof}
Note that it is easily seen that
\begin{equation}\label{eq:Aone}
\eta(z)\geqslant\eta(1-z)
\end{equation}
for $z\in[0,\frac12]$ by Elementary Calculus. In what follows, we show the desired inequality for $a,b\in[0,1]$.
\begin{itemize}
\item If $|a-b|\leqslant \frac12$, then $c=|a-b|\leqslant\frac12$. Set $g_c(x)=\eta(x+c)-\eta(x)$ for $0\leqslant
x\leqslant1-c$. On the open interval $(0,1-c)$,
$$
  g_c'(x)=\log\tfrac{x}{x+c}<0.
$$
Thus $g_c$ decreases on $(0,c)$ from $g_c(0)=\eta(c)$ to $g_c(1-c)=-\eta(1-c)$, i.e.,
$$
-\eta(1-c)\leqslant g_c(x)\leqslant \eta(c).
$$
Thus $|g_c(x)|\leqslant\max(|g_c(0)|,|g_c(1-c)|)=\eta(c)$ by \eqref{eq:Aone}. For $x_0=\min(a,b)$, we get that
$$
|\eta(a)-\eta(b)|=|g_c(x_0)|\leqslant \eta(c).
$$
\item If $|a-b|\geqslant \frac12$, then $c=1-|a-b|\leqslant\frac12$. Define
$G_c(y)=\eta(y+1-c)-\eta(y)$ for $0\leqslant y\leqslant c$. On the open interval $(0,c)$,
$$
G'_c(y)=\eta'(y+1-c)-\eta'(y)=\log\tfrac{y}{y+1-c}\leqslant0,
$$
implying that $G_c$ decreases on $(0,c)$ from $G_c(0)=\eta(1-c)$ to $G_c(c)=-\eta(c)$, i.e.,
$$
-\eta(c)\leqslant G_c(y)\leqslant \eta(1-c).
$$
Hence $|G_c(y)|\leqslant\max(|G_c(0)|,|G_c(c)|)=\eta(c)$ for
$c\in[0,\frac12]$ by \eqref{eq:Aone}. Let $y_0=\min(a,b)$, then
$$
|\eta(a)-\eta(b)| = |G_c(y_0)|\leqslant\eta(c).
$$
\end{itemize}
In summary, $ |\eta(a)-\eta(b)|\leqslant\eta(c)$ for $c=\min(|a-b|,1-|a-b|)$, where $a,b\in[0,1]$.
\end{proof}

The theorem immediately yields a sharp square-root envelope.

\begin{corollary}\label{cor:2surf}
For all $a,b\in[0,1]$ and $\alpha\in(0,1)$, it holds that
\begin{equation}
  |\eta(a)-\eta(b)|  \leqslant\tfrac1{\mathrm{e}(1-\alpha)}|a-b|^\alpha.
  \label{eq:scalar-holder}
\end{equation}
\end{corollary}

\begin{figure}[ht]
\centering
\includegraphics[width=0.6\textwidth]{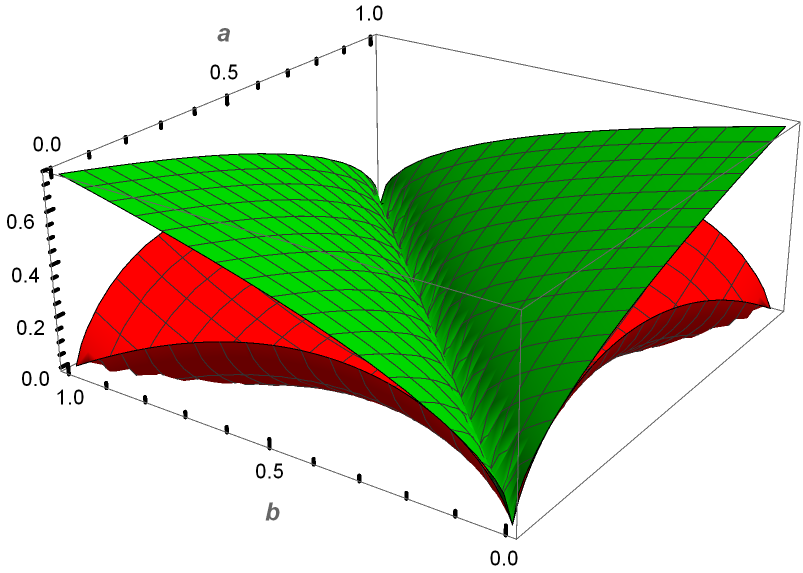}
\caption{The two expressions in Corollary~\ref{cor:2surf}:
$\frac{2}{\mathrm{e}}|a-b|^{\frac12}$ (green), and
$|a\ln a-b\ln b|$ (red).} \label{fig:2surf}
\end{figure}

\begin{proof}
Note that, on $(0,1)$,
\begin{eqnarray*}
 \tfrac{\eta(x)}{x^\alpha}  =-x^{1-\alpha}\log x.
\end{eqnarray*}
The right side is maximized at
$x_\alpha=\exp\Big(-\tfrac1{1-\alpha}\Big)\in(0,\frac12)$ by $\alpha\in(0,1)$.
For $1>x>0$, it holds that
$$
\tfrac{\eta(x)}{x^\alpha}\leqslant -x^{1-\alpha}_\alpha\log
x_\alpha=\tfrac1{\mathrm{e}(1-\alpha)} \iff \eta(x)\leqslant
\tfrac1{\mathrm{e}(1-\alpha)}x^\alpha.
$$
Therefore, via $c=\min(|a-b|,1-|a-b|)$ for $a,b\in[0,1]$,
\begin{eqnarray*}
|\eta(a)-\eta(b)|\leqslant \eta(c)
\leqslant\tfrac1{\mathrm{e}(1-\alpha)}c^\alpha
\leqslant\tfrac1{\mathrm{e}(1-\alpha)}|a-b|^\alpha.
\end{eqnarray*}
Therefore, we get the desired inequality.
\end{proof}
Figure~\ref{fig:2surf}
illustrates the two surfaces appearing in \eqref{eq:scalar-holder} over the
square $[0,1]^2$ for $\alpha=\frac12$.
The exponent $\frac12$ is useful but is not a maximal H\"{o}lder exponent:
$\eta$ is H\"{o}lder continuous for every exponent $\alpha<1$ and is
not Lipschitz at the origin. This distinction matters when comparing
a convenient square-root estimate with the sharper asymptotic
modulus $\delta\ln(\frac1\delta)$.

The Lambert function is defined by $W(z)\mathrm{e}^{W(z)}=z$. On
$[-\mathrm{e}^{-1},0)$ it has two real branches, $W_0$ and $W_{-1}$
\cite{CorlessGonnetHareJeffreyKnuth1996,Mezo2022}, see the following Figure~\ref{fig:wfgraph}.
\begin{figure}[ht]
\centering
\includegraphics[width=0.6\textwidth]{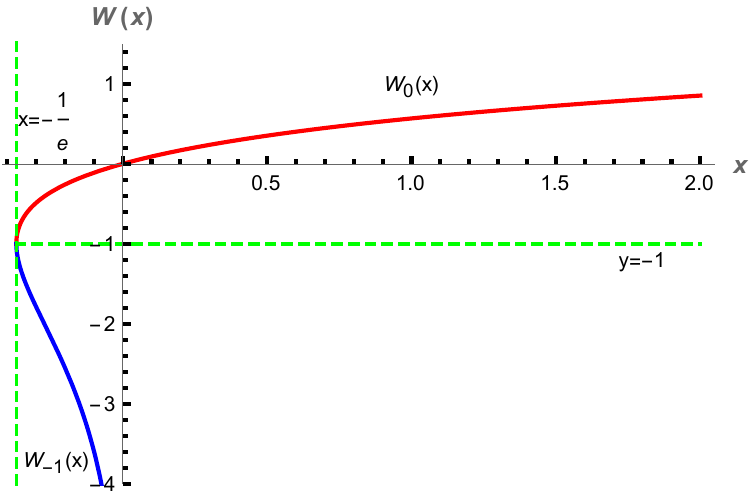}
\caption{Graphs of $W_0(x)$ (red) and $W_{-1}(x)$ (blue) on their
real domains.} \label{fig:wfgraph}
\end{figure}
Solving
$\eta(x)=r$ gives
\begin{equation*}
x_-(r)=\exp(W_{-1}(-r)),  \quad  x_+(r)=\exp(W_0(-r)),  \quad 0<r<\mathrm{e}^{-1}.
\end{equation*}
On the endpoint branch $0\leqslant\delta\leqslant \mathrm{e}^{-1}$,
\begin{equation}\label{eq:lambert-inversion}
  \eta(\delta)\leqslant r  \quad\Longleftrightarrow\quad  \delta\leqslant\exp(W_{-1}(-r)),  \qquad 0\leqslant r\leqslant \mathrm{e}^{-1}.
\end{equation}
This is an exact inversion of the scalar modulus, not a uniformly
stronger substitute for the optimal finite-dimensional entropy
continuity theorem.

Near the branch point, Taylor's theorem gives valid global one-sided
estimates
\begin{equation*}
0\leqslant \mathrm{e}^{-1}-x_-(r)  \leqslant\sqrt{\tfrac{2}{\mathrm{e}}\left(\mathrm{e}^{-1}-r\right)},\\
\quad   0\leqslant x_+(r)-\mathrm{e}^{-1}  \leqslant\sqrt{2\left(\mathrm{e}^{-1}-r\right)}.
\end{equation*}
The unequal constants reflect the fact that $-\eta''(x)=\frac1x$ is
bounded below by $\mathrm{e}$ on the left branch but only by $1$ on the
full right branch.

We should also remark here that \eqref{eq:scalar-exact-modulus} and \eqref{eq:Aone} are basically viewed as the immediate consequences of upper H\"{o}lder continuity and lower H\"{o}lder continuity  of Lambert  \texorpdfstring{$W$}{W}:
\begin{theorem}[Upper/lower H\"{o}lder continuity of \texorpdfstring{$W$}{W}]\label{th:W}
For all $x$ and $y$ in $[-\frac1{\mathrm{e}},0)$, the complete families of sharp power estimates are
\begin{eqnarray}\label{eq:holdercontinuityofW}
\tfrac{\mathrm{e}-1}{\mathrm{e}^{1-u}}|x-y|^{u}&\geqslant& \big|\mathrm{e}^{W_0(x)}-\mathrm{e}^{W_0(y)}\big|\notag\\
&\geqslant &\big|\mathrm{e}^{W_{-1}(x)}-\mathrm{e}^{W_{-1}(y)}\big|\geqslant \mathrm{e}^v\big(1-\tfrac1v\big)^v |x-y|^v
\end{eqnarray}
for any $u\in(0,\frac12]$ and $v\in(1,+\infty)$.
\end{theorem}

Indeed, from \eqref{eq:holdercontinuityofW}, for $v>1$, denote $\alpha=\frac1v$, we see that
\begin{eqnarray*}
\mathrm{e}^v\big(1-\tfrac1v\big)^v |x-y|^v&\leqslant& \big|\mathrm{e}^{W_{-1}(x)}-\mathrm{e}^{W_{-1}(y)}\big| \\
\iff |x-y| &\leqslant& \tfrac1{\mathrm{e}(1-\alpha)}\big|\mathrm{e}^{W_{-1}(x)}-\mathrm{e}^{W_{-1}(y)}\big|^\alpha.
\end{eqnarray*}
Letting $x=\eta(a)$ and $y=\eta(b)$ for $a,b\in[0,1]$ in the above inequality, we get the desired inequality \eqref{eq:scalar-holder} after a slight discussion.
\begin{corollary}\label{cor:xlx}
Let $\boldsymbol{p},\boldsymbol{q}$ be two $d$-dimensional probability vectors, and $\alpha\in(0,1)$. Then
\begin{equation}\label{eq:lin}
|H(\boldsymbol{p}) - H(\boldsymbol{q})| \leqslant  \tfrac{d^{1-\alpha}}{\mathrm{e}(1-\alpha)}
\|\boldsymbol{p}-\boldsymbol{q}\|_1^\alpha,
\end{equation}
where $\|\boldsymbol{p}-\boldsymbol{q}\|_1 = \sum_{k=1}^{d}|p_k-q_k|$ is the
$\ell^1$-distance.
\end{corollary}

\begin{proof}
Using the triangle inequality, Corollary~\ref{cor:2surf}, and the
concavity of $t\mapsto t^\alpha$ for $0<\alpha<1$, we obtain
\begin{align*}
|H(\boldsymbol{p}) - H(\boldsymbol{q})|
 &\leqslant \sum_{k=1}^{d} | \eta(p_k) - \eta(q_k)|  \leqslant \tfrac1{\mathrm{e}(1-\alpha)}\sum_{k=1}^{d} |p_k-q_k|^\alpha \\
 &= \tfrac d{\mathrm{e}(1-\alpha)} \left( \tfrac{1}{d} \sum_{k=1}^{d} |p_k-q_k|^\alpha \right)\leqslant \tfrac d{\mathrm{e}(1-\alpha)} \left( \tfrac{1}{d} \sum_{k=1}^{d} |p_k-q_k| \right)^\alpha \\
 &= \tfrac{d^{1-\alpha}}{\mathrm{e}(1-\alpha)} \|\boldsymbol{p}-\boldsymbol{q}\|_1^\alpha.
\end{align*}
Hence the result.
\end{proof}

\begin{corollary}
Let $\rho$ and $\sigma$ be density matrices in
$\mathcal{D}(\mathbb{C}^d)$, and $\alpha\in(0,1)$. Then
\begin{equation}\label{eq:vneq}
|S(\rho)-S(\sigma)|\leqslant \tfrac{d^{1-\alpha}}{\mathrm{e}(1-\alpha)}
\|\rho-\sigma\|_1^\alpha.
\end{equation}
\end{corollary}

\begin{proof}
Let $\{\lambda_i\}_{i=1}^n$ and $\{\mu_i\}_{i=1}^n$ be the
eigenvalues of $\rho$ and $\sigma$, respectively, arranged in
non-increasing order. By Mirsky's inequality for the Schatten 1-norm
(which coincides with the trace norm), we have $\sum_{i=1}^n
|\lambda_i - \mu_i| \leqslant \|\rho-\sigma\|_1$. Applying
Corollary~\ref{cor:xlx} to the probability vectors
$\boldsymbol{\lambda}$ and $\boldsymbol{\mu}$ gives the result.
\end{proof}

From the above observations, it follows that \eqref{eq:scalar-holder}, \eqref{eq:holdercontinuityofW}--\eqref{eq:vneq} are \emph{new} and, to the best of our knowledge, have not appeared previously.

For states on a $d$-dimensional Hilbert space, the sharp
Fannes--Audenaert inequality is
\begin{equation}
  |S(\rho)-S(\sigma)|
  \leqslant T\log(d-1)+h_2(T),
  \qquad 0\leqslant T\leqslant1-\tfrac1d,
  \label{eq:fannes-audenaert}
\end{equation}
where $T:=\frac12\|\rho-\sigma\|_1$ and $h_2(T):=-T\log
T-(1-T)\log(1-T)$ \cite{Fannes1973,Audenaert2007}. For larger $T$,
the trivial bound $|S(\rho)-S(\sigma)|\leqslant\log d$ applies. The
quantum statement follows from the classical sharp bound and the
trace-norm perturbation inequality for ordered eigenvalue lists. The
Lambert formula \eqref{eq:lambert-inversion} is most useful when a
proof isolates one small eigenvalue or a binary entropy term and one
wishes to solve analytically for the admissible error.

For the mixture
$\rho_\varepsilon=(1-\varepsilon)\rho+\varepsilon\tau$, no general
one-sided sign can be assigned to $S(\rho_\varepsilon)-S(\rho)$. If
$\rho$ and $\tau$ have orthogonal supports, the exact identity is
\begin{equation*}
S(\rho_\varepsilon) =h_2(\varepsilon)+(1-\varepsilon)S(\rho)+\varepsilon S(\tau).
\end{equation*}
In general, $T(\rho_\varepsilon,\rho)=\varepsilon T(\tau,\rho)$ and
\eqref{eq:fannes-audenaert} gives the appropriate two-sided
estimate.

Although $\frac{d^{1-\alpha}}{\mathrm{e}(1-\alpha)}\|\rho-\sigma\|^\alpha_1$ is not as tight as the Fannes--Audenaert bound, it provides an adjustable, power-law upper bound that is easy to combine with other $\alpha$-parametrized inequalities; after optimizing $\alpha$, it is of the same order as the sharp bound, differing only by a constant factor. Its value therefore lies in its manipulability and methodological interface, not in achieving the final optimal constant. If the goal is the sharpest final estimate, one should use Fannes--Audenaert; if the goal is a simple, adjustable proof that can be embedded in a broader $\alpha$-framework, then  $\frac{d^{1-\alpha}}{\mathrm{e}(1-\alpha)}\|\rho-\sigma\|^\alpha_1$ is still interesting and useful.

\subsection{Subadditivity}%2.5

The mutual information of a bipartite state is
\begin{equation*}
I(A:B)_\rho  :=S(A)_\rho+S(B)_\rho-S(AB)_\rho.
\end{equation*}
It is exactly a relative entropy:
\begin{equation}
I(A:B)_\rho =D(\rho_{AB}||\rho_A\otimes\rho_B).
\label{eq:mutual-relative}
\end{equation}

\begin{theorem}[Subadditivity]
For every bipartite state $\rho_{AB}$,
\begin{equation}
  S(AB)_\rho\leqslant S(A)_\rho+S(B)_\rho.
  \label{eq:subadditivity}
\end{equation}
Equality holds if and only if $\rho_{AB}=\rho_A\otimes\rho_B$.
\end{theorem}

\begin{proof}
Equation~\eqref{eq:mutual-relative} and Klein's inequality give
\eqref{eq:subadditivity}. Equality in Klein's inequality gives the
product-state condition.
\end{proof}

Thus $I(A:B)$ measures the full departure from a product state, not
merely the presence of selected two-point correlations.

\subsection{The Araki--Lieb triangle inequality}%2.6

\begin{theorem}[Araki--Lieb]
For every bipartite state $\rho_{AB}$,
\begin{equation}
  |S(A)_\rho-S(B)_\rho|\leqslant S(AB)_\rho.
  \label{eq:araki-lieb}
\end{equation}
\end{theorem}

\begin{proof}
Purify $\rho_{AB}$ to $|\psi\rangle_{ABC}$. Subadditivity for $BC$
gives
\begin{equation*}
S(A)=S(BC)\leqslant S(B)+S(C)=S(B)+S(AB).
\end{equation*}
Interchanging $A$ and $B$ gives $S(B)\leqslant S(A)+S(AB)$. Combining the
two inequalities proves \eqref{eq:araki-lieb}. This purification
proof is equivalent to the original triangle inequality of Araki and
Lieb \cite{ArakiLieb1970}.
\end{proof}

The conditional entropy $S(A|B)=S(AB)-S(B)$ therefore obeys
\begin{equation*}
-S(A)\leqslant S(A| B)\leqslant S(A).
\end{equation*}
Unlike its classical counterpart, it can be negative; for a
maximally entangled state of Schmidt rank $d$, $S(A| B)=-\log d$.

\subsection{Joint convexity and data processing}%2.7

Quantum relative entropy is jointly convex:
\begin{equation}\label{eq:joint-convexity}
D\left(\sum_jp_j\rho_j||\sum_jp_j\sigma_j\right) \leqslant\sum_jp_jD(\rho_j||\sigma_j).
\end{equation}
This follows from Lieb's concavity theorem or, equivalently, from
the operator perspective of $-\log(\cdot)$ \cite{Lieb1973,Effros2009}.
Joint convexity gives a short finite-dimensional proof of
monotonicity under partial trace. Let $\{\boldsymbol{U}_j\}_{j=1}^{d_B^2}$ be a
unitary error basis on $B$. Twirling yields
\begin{equation}\label{eq:twirling}
\tfrac1{d_B^2}\sum_j (\mathbb I_A\otimes \boldsymbol{U}_j)\rho_{AB}(\mathbb I_A\otimes \boldsymbol{U}_j^\dagger)  =\rho_A\otimes\tfrac{\mathbb I_B}{d_B},
\end{equation}
and the same identity for $\sigma_{AB}$. Joint convexity and unitary
invariance therefore imply
\begin{equation}\label{eq:partial-trace-dpi}
D(\rho_A||\sigma_A)  \leqslant D(\rho_{AB}||\sigma_{AB}).
\end{equation}

\begin{theorem}[Data processing]
For every quantum channel $\Phi$ and states $\rho,\sigma$,
\begin{equation*}
D(\rho||\sigma)  \geqslant D(\Phi(\rho)||\Phi(\sigma)).  
\end{equation*}
\end{theorem}

\begin{proof}
Write $\Phi(\boldsymbol{X})=\mathrm{Tr}_E[\boldsymbol{VXV}^\dagger]$ as in \eqref{eq:stinespring}. Relative
entropy is invariant under an isometry, and
\eqref{eq:partial-trace-dpi} applies to the final partial trace.
Hence
\begin{equation*}
D(\rho||\sigma)  =D(\boldsymbol{V}\rho \boldsymbol{V}^\dagger|| \boldsymbol{V}\sigma \boldsymbol{V}^\dagger)
\geqslant D(\Phi(\rho)||\Phi(\sigma)).
\end{equation*}
The result was developed in this form by Lindblad and Uhlmann
\cite{Lindblad1975,Uhlmann1977}; monotonicity remains valid under
positive trace-preserving maps \cite{MullerHermesReeb2017}.
\end{proof}

\subsection{Strong subadditivity}%2.8

\begin{theorem}[Strong subadditivity]
For every tripartite state $\rho_{ABC}$,
\begin{equation*}
S(ABC)_\rho+S(B)_\rho  \leqslant S(AB)_\rho+S(BC)_\rho. 
\end{equation*}
Equivalently, $I(A:C| B)_\rho\geqslant0$.
\end{theorem}

\begin{proof}
Apply data processing under $\Phi=\mathrm{Tr}_C$ to the pair
\begin{equation*}
\rho_{ABC}, \qquad  \sigma_{ABC}=\rho_A\otimes\rho_{BC}.
\end{equation*}
The output pair is $\rho_{AB}$ and $\rho_A\otimes\rho_B$. Direct
calculation gives
\begin{eqnarray*}
D(\rho_{ABC}||\rho_A\otimes\rho_{BC})  &=&S(A)+S(BC)-S(ABC),\\
D(\rho_{AB}||\rho_A\otimes\rho_B) &=&S(A)+S(B)-S(AB).
\end{eqnarray*}
Subtracting the second line from the first yields precisely
$I(A:C| B)_\rho$. Data processing proves its non-negativity. This
reduction is equivalent to the original Lieb--Ruskai theorem
\cite{LiebRuskai1973PRL,LiebRuskai1973JMP}.
\end{proof}

Two useful consequences are conditioning reduces entropy,
\begin{equation*}
S(A| BC)\leqslant S(A| B),
\end{equation*}
and the chain rule
\begin{equation}\label{eq:chainrule}
I(A:CD| B)  =I(A:C| B)+I(A:D| BC).  
\end{equation}
Because both terms on the right are nonnegative, the left side
vanishes if and only if both right-hand terms vanish.

There is also an exact exponential representation. With logarithms
tensored by identities on the missing subsystems, define
\begin{equation}\label{eq:cmi-exponential-state}
\Omega_{ABC}  :=\exp(\log\rho_{AB}+\log\rho_{BC}-\log\rho_B).  
\end{equation}
Then
\begin{equation*}
I(A:C| B)_\rho  =\mathrm{Tr}[\rho_{ABC}(\log\rho_{ABC}-\log\Omega_{ABC})].  
\end{equation*}
The second argument need not be normalized. Lieb's three-matrix
inequality implies $\mathrm{Tr}[\Omega_{ABC}]\leqslant1$, so the generalized Klein
inequality \eqref{eq:klein-unnormalized} again gives non-negativity.
This is an alternative proof architecture, not a replacement for the
data-processing identity \cite{LiebRuskai1973JMP,Ruskai2002}.

%======================================================================%
\section{Systematic characterization of saturation conditions}\label{sec:saturation}%3
%======================================================================%

\subsection{Classical conditional independence}%3.1

For a classical distribution $p(a,b,c)$,
\begin{equation}\label{eq:classical-cmi}
I(A:C| B)  =\sum_{b:p(b)>0}p(b) D(p_{AC| b}|| p_{A| b}p_{C| b}).  
\end{equation}
Therefore $I(A:C| B)=0$ if and only if
\begin{equation*}
p(a,c| b)=p(a| b)p(c| b)  
\end{equation*}
for every $b$ of positive probability. Equivalently, $A-B-C$ is a
classical Markov chain. The quantum equality theorem replaces the
pointwise conditioning variable $b$ by a direct sum of tensor
factors.

\subsection{Equality in subadditivity and concavity}%3.2

The equality case of subadditivity has already been proved:
\begin{equation*}
S(AB)=S(A)+S(B) \iff  \rho_{AB}=\rho_A\otimes\rho_B.
\end{equation*}
This equivalence is stronger than the vanishing of any fixed family
of correlation functions. It says that every joint measurement
factorizes.

Likewise, the concavity gap is the average relative entropy in
\eqref{eq:holevo-identity}. Hence
\begin{equation*}
S\left(\sum_xp_x\rho_x\right)=\sum_xp_xS(\rho_x)
\end{equation*}
if and only if all positively weighted states coincide. By contrast,
equality in the upper mixing bound \eqref{eq:entropy-mixing-upper}
requires perfect distinguishability, equivalently pairwise
orthogonal supports.

\subsection{Equality in the Araki--Lieb inequality}%3.3

Assume $S(A)\geqslant S(B)$. Equality in \eqref{eq:araki-lieb} then means
\begin{equation}\label{eq:araki-lieb-oriented}
S(A)=S(B)+S(AB).  
\end{equation}

\begin{theorem}[Araki--Lieb equality structure]
Let $\rho_{AB}$ be finite dimensional and suppose $S(A)\geqslant S(B)$.
Then \eqref{eq:araki-lieb-oriented} holds if and only if there is a
factorization of the support of $\rho_A$,
\begin{equation}\label{eq:araki-support-factor}
\mathrm{supp}[\rho_A]\cong\mathcal H_{A_L}\otimes \mathcal H_{A_R},  
\end{equation}
such that, up to the corresponding isometry,
\begin{equation}\label{eq:araki-equality-structure}
\rho_{AB}  =\rho_{A_L}\otimes|\psi\rangle \langle\psi|_{A_RB},  
\end{equation}
where $|\psi\rangle_{A_RB}$ is pure. The analogous statement with $A$
and $B$ interchanged holds when $S(B)\geqslant S(A)$.
\end{theorem}

\begin{proof}
Purify $\rho_{AB}$ to $|\Psi\rangle_{ABC}$. Equation \eqref{eq:araki-lieb-oriented} becomes
\begin{equation*}
S(BC)=S(B)+S(C),
\end{equation*}
because $S(A)=S(BC)$ and $S(AB)=S(C)$. Equality in subadditivity
gives $\rho_{BC}=\rho_B\otimes\rho_C$. A purification of a product
state is, up to an isometry on the purifying system, a tensor
product of purifications. Thus the support of $A$ factorizes as in
\eqref{eq:araki-support-factor} and
\begin{equation*}
|\Psi\rangle_{ABC}  \cong|\phi\rangle_{A_LC}\otimes |\psi\rangle_{A_RB}.
\end{equation*}
Tracing out $C$ gives \eqref{eq:araki-equality-structure}. The
converse follows by direct evaluation of the three entropies. This
form of the equality condition is discussed in
\cite{Ruskai2002,ZhangWu2012,CarlenLieb2012}.
\end{proof}

For a pure bipartite state, $S(AB)=0$ and $S(A)=S(B)$, so both
orientations are saturated. For a mixed state, saturation forces the
one-sided purification structure above and is therefore highly
nongeneric.

\subsection{Petz equality for data processing}%3.4

Let $\Phi$ be a channel and let $\sigma$ be a reference state. On
$\mathrm{supp}[\Phi(\sigma)]$ define the Petz map
\begin{equation}\label{eq:petz-map}
\mathcal R_{\sigma,\Phi}^{\mathrm P}(\boldsymbol{X})  :=\sigma^{\frac12}  \Phi^*\left( \Phi(\sigma)^{-\frac12}\boldsymbol{X}\Phi(\sigma)^{-\frac12}\right)
\sigma^{\frac12}.
\end{equation}
It is completely positive and trace preserving on the supported
input algebra; it can be extended arbitrarily to a channel on the
orthogonal complement.

\begin{theorem}[Petz sufficiency criterion]
Let $\rho$ and $\sigma$ be states with
$\mathrm{supp}[\rho]\subseteq\mathrm{supp}[\sigma]$. Then
\begin{equation*}
D(\rho||\sigma)  =D(\Phi(\rho)||\Phi(\sigma))  
\end{equation*}
if and only if
\begin{equation*}
\mathcal R_{\sigma,\Phi}^{\mathrm P}(\Phi(\rho))=\rho.
\end{equation*}
Moreover, $\mathcal R_{\sigma,\Phi}^{\mathrm P}(\Phi(\sigma))=\sigma$
automatically on the relevant support.
\end{theorem}

This theorem is the finite-dimensional form of Petz's sufficiency
theory \cite{Petz1986,Petz1988,Petz2003}. Equality means that $\Phi$
loses no information needed to distinguish $\rho$ from $\sigma$. The
assertion is stronger than the existence of an arbitrary left
inverse on one state: the same recovery map reconstructs both
members of the statistical pair.

\subsection{Entropy-preserving quantum channels}%3.5

Let $\mathcal H_d$ be a $d$-dimensional Hilbert space, and let $\Phi$ be a unital channel on $\mathrm D(\mathcal H_d)$, i.e., $\Phi(\mathbb I_d)=\mathbb I_d$. For every $\rho\in\mathrm D(\mathcal H_d)$,
\begin{equation}\label{eq:unitalchannelequality}
S(\Phi(\rho)) - S(\rho)\geqslant S(\rho||\Phi^*\circ\Phi(\rho)),
\end{equation}
where $D(\rho||\sigma)$ denotes the quantum relative entropy. Indeed,
\begin{eqnarray*}
S(\Phi(\rho)) - S(\rho) &=& \mathrm{Tr}[\rho\log\rho] -
\mathrm{Tr}[\Phi(\rho)\log\Phi(\rho)]\\
&=&\mathrm{Tr}[\rho\log\rho] - \mathrm{Tr}[\rho\Phi^*(\log\Phi(\rho))]\\
&\geqslant& \mathrm{Tr}[\rho\log\rho] -
\mathrm{Tr}[\rho(\log(\Phi^*\circ\Phi)(\rho))]\\
&=&D(\rho||(\Phi^*\circ\Phi)(\rho)).
\end{eqnarray*}
Here $\Phi^*$  denotes the dual map of $\Phi$. The inequality follows from the operator concavity of the logarithm and the operator Jensen inequality for positive unital maps, applied to $\Phi^*$

If $S(\Phi(\rho))=S(\rho)$, then \eqref{eq:unitalchannelequality} gives $D(\rho||(\Phi^*\circ\Phi)(\rho))=0$, and hence $\Phi^*\circ\Phi(\rho)=\rho$. The converse follows from \cite{Zhang2011}. Therefore,
\begin{theorem}
For a unital channel $\Phi$ and any state $\rho$,  we have
\begin{equation*}
S(\Phi(\rho))=S(\rho) \iff \Phi^*\circ\Phi(\rho)=\rho.
\end{equation*}
\end{theorem}
This theorem gives the exact equality condition for the fact that the entropy never decreases under a unital channel, meaning the state $\rho$ is a fixed point of the composite adjoint channel. Physically, this says that entropy preservation under a unital channel is equivalent to state-dependent recoverability and the absence of irreversible information loss, and it generalizes the unitary case where $\Phi^*\circ\Phi=\mathrm{id}$. This result was first obtained by Zhang and Wu \cite{Zhang2011} and later generalized by Buscemi, Das, and Wilde \cite{Buscemi2016}.

\subsection{Equality in strong subadditivity}%3.6

Use the pair from the proof of strong subadditivity,
\begin{equation*}
  (\rho_{ABC},\rho_A\otimes\rho_{BC}),  \qquad \Phi=\mathrm{Tr}_C.
\end{equation*}
The Petz map factorizes as $\mathrm{id}_A\otimes\mathcal R_{B\to BC}^{\mathrm P}$,
where
\begin{equation}
  \mathcal R_{B\to BC}^{\mathrm P}(\boldsymbol{X}_B)
  =\rho_{BC}^{\frac12}
  \left(\rho_B^{-\frac12}\boldsymbol{X}_B\rho_B^{-\frac12}\otimes I_C\right)
  \rho_{BC}^{\frac12}.
  \label{eq:petz-ssa}
\end{equation}

\begin{theorem}[Equivalent forms of SSA saturation]
For a finite-dimensional state $\rho_{ABC}$, the following are
equivalent:
\begin{enumerate}[(i)]
\item $I(A:C| B)_\rho=0$.
\item Equality holds in data processing under $\mathrm{Tr}_C$ for the pair $(\rho_{ABC},\rho_A\otimes\rho_{BC})$.
\item The Petz map recovers the state:
\begin{equation*}
\rho_{ABC}  =(\mathrm{id}_A\otimes\mathcal R_{B\to BC}^{\mathrm P})(\rho_{AB}).  
\end{equation*}
\item There exists a channel $\mathcal R_{B\to BC}$ such that
\begin{equation}\label{eq:ssa-some-recovery}
\rho_{ABC}=(\mathrm{id}_A\otimes\mathcal R_{B\to BC})(\rho_{AB})  \quad\text{and}\quad   \mathcal R_{B\to BC}(\rho_B)=\rho_{BC}.  
\end{equation}
\end{enumerate}
\end{theorem}

\begin{proof}
The calculation in the proof of strong subadditivity identifies
$I(A:C| B)$ with the relative-entropy loss in item (ii), so (i)
and (ii) are equivalent. Petz's criterion gives
(ii)$\Leftrightarrow$(iii), and (iii) implies (iv). Conversely, if
(iv) holds, data processing first under $\mathrm{Tr}_C$ and then under
$\mathrm{id}_A\otimes\mathcal R$ sandwiches the two relative entropies between
equal endpoints. Hence equality holds and the conditional mutual
information vanishes.
\end{proof}

One may equally trace out $A$ and recover $A$ from $B$. The two
orientations are dual descriptions of the same Markov condition.

\subsection{Direct-sum structure of quantum Markov states}%3.7

\begin{theorem}[Hayden--Jozsa--Petz--Winter]
A finite-dimensional state $\rho_{ABC}$ satisfies $I(A:C|
B)_\rho=0$ if and only if there is a decomposition
\begin{equation}\label{eq:markov-space-decomposition}
\mathcal H_B  =\bigoplus_j \mathcal H_{B_j^L}\otimes\mathcal H_{B_j^R}  
\end{equation}
such that
\begin{equation}\label{eq:markov-state-decomposition}
\rho_{ABC} =\bigoplus_j p_j\,    \rho_{AB_j^L}^{(j)}\otimes\rho_{B_j^RC}^{(j)}.  
\end{equation}
Here $(p_j)_j$ is a probability distribution and the states in each
block are normalized.
\end{theorem}

The theorem was proved in \cite{HaydenJozsaPetzWinter2004}. Its
decomposition is closely related to the Koashi--Imoto theorem for
operations that leave a family of states invariant
\cite{KoashiImoto2002}. A proof begins with the fixed-point algebra
of a recovery channel, decomposes that finite-dimensional
$C^*$-algebra into matrix blocks, and uses equality in data
processing to show that correlations with $A$ and $C$ occupy
complementary tensor factors within each block.

The direct sum in \eqref{eq:markov-space-decomposition} is
essential. The label $j$ is classical information stored in $B$.
Conditional on $j$, $b_j^L$ carries all correlations with $A$ and
$b_j^R$ carries all correlations with $C$. A single tensor
factorization of $B$ cannot describe all equality states.

Tracing out $B$ in \eqref{eq:markov-state-decomposition} gives
\begin{equation*}
\rho_{AC}=\sum_jp_j\rho_A^{(j)}\otimes\rho_C^{(j)},  
\end{equation*}
so the outer marginal of an exact quantum Markov chain is separable.
The converse is false: a separable $AC$ marginal alone does not
determine a Markov extension through a specified system $B$.

\begin{example}[Classical and purely quantum blocks]
If every block in \eqref{eq:markov-space-decomposition} is one
dimensional on both sides, the state is an ordinary classical Markov
distribution. At the other extreme, with one block and $B=b_L\otimes
b_R$, every state of the form $\rho_{Ab_L}\otimes\rho_{b_RC}$ is
Markov. General equality states combine these two mechanisms.
\end{example}

\subsection{Exponential comparison bounds}%3.8

The exact equality condition also appears in a comparison with the
generally unnormalized operator
\begin{equation}\label{eq:omega-repeat}
\Omega_{ABC}  =\exp(\log\rho_{AB}+\log\rho_{BC}-\log\rho_B)  
\end{equation}
from \eqref{eq:cmi-exponential-state}. Assume first that all
relevant marginals are positive definite. Since
$\mathrm{Tr}[\Omega_{ABC}]\leqslant1$, the Hilbert--Schmidt distance between the
positive square roots gives a measurement-free lower bound on
conditional mutual information. The proof uses the
Peierls--Bogoliubov and Golden--Thompson inequalities
\cite{BebianoLemosProvidencia2005,Golden1965,Thompson1965}.

\begin{theorem}[Square-root exponential bound]
For a strictly positive tripartite state,
\begin{equation}
  I(A:C| B)_\rho   \geqslant   \|\sqrt{\rho_{ABC}}-\sqrt{\Omega_{ABC}}\|_2^2.
  \label{eq:cmi-square-root-bound}
\end{equation}
Consequently,
\begin{equation*}
I(A:C| B)_\rho=0   \iff  \log\rho_{ABC}+\log\rho_B   =\log\rho_{AB}+\log\rho_{BC}.
\end{equation*}
For singular states, the assertion is understood after compression
to the common support or by a faithful regularization.
\end{theorem}

\begin{proof}
Put $\boldsymbol{H}=\log\rho_{ABC}$ and $\boldsymbol{K}=\tfrac12(\log\Omega_{ABC}-\log\rho_{ABC})$. The Peierls--Bogoliubov inequality and $\mathrm{Tr}[\rho_{ABC}]=1$ imply
\begin{equation*}
\exp\left(-\tfrac12 I(A:C| B)_\rho\right)  \leqslant   \mathrm{Tr}\Big[\exp\left(\tfrac12\log\rho_{ABC}   +\tfrac12\log\Omega_{ABC}\right)\Big].  
\end{equation*}
Golden--Thompson then gives
\begin{equation}\label{eq:gt-cmi-step}
\exp\left(-\tfrac12 I(A:C| B)_\rho\right)  \leqslant \mathrm{Tr}\Big[\sqrt{\rho_{ABC}}\sqrt{\Omega_{ABC}}\Big].  
\end{equation}
For positive $\boldsymbol{X},\boldsymbol{Y}$,
\begin{equation*}
\mathrm{Tr}\Big[\sqrt{\boldsymbol{X}}\sqrt{\boldsymbol{Y}}\Big] =\tfrac12\left(    \mathrm{Tr}[\boldsymbol{X}]+\mathrm{Tr} [\boldsymbol{Y}]-\|\sqrt{\boldsymbol{X}}-\sqrt{\boldsymbol{Y}}\|_2^2  \right).
\end{equation*}
Using $\mathrm{Tr}[\rho_{ABC}]=1$ and $\mathrm{Tr}[\Omega_{ABC}]\leqslant1$ in
\eqref{eq:gt-cmi-step} yields
\begin{equation*}
\exp\left(-\tfrac12 I(A:C| B)_\rho\right)  \leqslant1-\tfrac12  \|\sqrt{\rho_{ABC}}-\sqrt{\Omega_{ABC}}\|_2^2.
\end{equation*}
Finally, $-2\log(1-\tfrac u2)\geqslant u$ gives
\eqref{eq:cmi-square-root-bound}. If the conditional mutual
information is zero, the distance vanishes, hence
$\rho_{ABC}=\Omega_{ABC}$ and the logarithmic identity follows. The
converse follows by direct substitution. Related formulations and
equality criteria appear in \cite{Ruskai2002,Zhang2013}.
\end{proof}

The proof is useful because each step has a transparent equality
condition. It also exposes a common bookkeeping error: in the
Peierls--Bogoliubov step one must take $\boldsymbol{H}=\log\rho$, not
$\boldsymbol{H}=\frac12\log\rho$, since $\mathrm{Tr}[\sqrt\rho]$ is generally not one.

The square-root bound has a trace-norm consequence. For positive
$\boldsymbol{X},\boldsymbol{Y}$,
\begin{eqnarray*}
\boldsymbol{X}-\boldsymbol{Y} &=&\frac12\Big(\sqrt{\boldsymbol{X}}-\sqrt{\boldsymbol{Y}}\Big)\Big(\sqrt{\boldsymbol{X}}+\sqrt{\boldsymbol{Y}}\Big)\\
&&+\frac12\Big(\sqrt{\boldsymbol{X}}+\sqrt{\boldsymbol{Y}}\Big)\Big(\sqrt{\boldsymbol{X}}-\sqrt{\boldsymbol{Y}}\Big).
\end{eqnarray*}
The Schatten Cauchy--Schwarz inequality therefore gives
\begin{equation*}
\|\boldsymbol{X}-\boldsymbol{Y}\|_1  \leqslant\|\sqrt{\boldsymbol{X}}-\sqrt{\boldsymbol{Y}}\|_2 \|\sqrt{\boldsymbol{X}}+\sqrt{\boldsymbol{Y}}\|_2.  
\end{equation*}
For $\boldsymbol{X}=\rho_{ABC}$ and $\boldsymbol{Y}=\Omega_{ABC}$, both traces are at most one
and $\|\sqrt{\boldsymbol{X}}+\sqrt{\boldsymbol{Y}}\|_2\leqslant2$. Consequently,
\begin{equation*}
I(A:C| B)_\rho  \geqslant\frac14\|\rho_{ABC}-\Omega_{ABC}\|_1^2.  
\end{equation*}
This resembles Pinsker's inequality but differs in an important
respect: $\Omega_{ABC}$ may be subnormalized and is not, in general,
an exact Markov state. The estimate measures failure of the
logarithmic equality operator, not distance to the Markov set.

For faithful states, the following are now equivalent:
\begin{align*}
I(A:C| B)_\rho=0
&\Longleftrightarrow \rho_{ABC}=\Omega_{ABC}\nonumber\\
&\Longleftrightarrow  \log\rho_{ABC}+\log\rho_B  =\log\rho_{AB}+\log\rho_{BC}.
\end{align*}
The logarithmic identity must not be exponentiated by separating its
summands unless the relevant operators commute. In general,
\begin{equation*}
\exp(\boldsymbol{X}+\boldsymbol{Y}+\boldsymbol{Z})\neq\exp(\boldsymbol{X})\exp(\boldsymbol{Y})\exp(\boldsymbol{Z}).
\end{equation*}
The single exponential in $\Omega_{ABC}$ is essential. In a
classical product basis all four logarithms commute, and the
identity reduces pointwise to
\begin{equation*}
\log p(a,b,c)+\log p(b)  =\log p(a,b)+\log p(b,c),
\end{equation*}
which is exactly $p(a,c| b)=p(a| b)p(c| b)$.

Equality in the two analytic inequalities used in the proof is also
instructive. Peierls--Bogoliubov is tight when the perturbation is
scalar on the support of the Gibbs state. Golden--Thompson is tight
when its two Hermitian arguments commute. The final equality
$I(A:C| B)=0$ forces the stronger state identity $\rho=\Omega$;
it should not be inferred merely by imposing commutation in one
intermediate step.

The same argument applies to a channel. Define the relative-entropy
loss
\begin{equation*}
\Delta_\Phi(\rho,\sigma)  :=D(\rho||\sigma)-D(\Phi(\rho)||\Phi(\sigma)) 
\end{equation*}
and the positive operator
\begin{equation*}
\Theta_{\rho,\sigma,\Phi}  :=\exp\bigl(   \log\sigma   +\Phi^*(\log\Phi(\rho)-\log\Phi(\sigma))    \bigr).  
\end{equation*}
Whenever the states are faithful, Peierls--Bogoliubov followed by
Golden--Thompson yields
\begin{equation*}
\Delta_\Phi(\rho,\sigma)  \geqslant-2\log\mathrm{Tr}\Big[\sqrt\rho\sqrt{\Theta_{\rho,\sigma,\Phi}}\Big].  
\end{equation*}
This bound is distinct from the fidelity-of-recovery inequality \cite{Sharma2015,Zhang2016}:
$\Theta$ is an exponential comparison operator and need not be a
recovered state. Its value is diagnostic rather than directly
operational.

\subsection{Approximate saturation and recovery}%3.9

Exact equality is rigid, but the recovery formulation admits a
stable quantitative version.

\begin{theorem}[Fidelity of recovery]
For every finite-dimensional state $\rho_{ABC}$ there exists a
channel $\mathcal R_{B\to BC}$ such that
\begin{equation}\label{eq:fawzi-renner}
I(A:C| B)_\rho  \geqslant-2\log  F\left(    \rho_{ABC},    (\mathrm{id}_A\otimes\mathcal R_{B\to BC})(\rho_{AB})  \right).  
\end{equation}
\end{theorem}

This is the Fawzi--Renner inequality in the root-fidelity convention
\eqref{eq:distance-fidelity} \cite{FawziRenner2015}. Later
refinements show that one may choose a universal recovery map built
from rotated Petz maps and depending only on $\rho_{BC}$ and the
partial trace, not on the recovered state $\rho_{ABC}$
\cite{JungeRennerSutterWildeWinter2018,SutterBertaTomamichel2017}. A
rotated Petz map has the form
\begin{equation*}
\mathcal R_{\sigma,\Phi}^{t}(\boldsymbol{X})  =\sigma^{\frac{1+\mathrm{i}t}2}  \Phi^*\left( \Phi(\sigma)^{-\frac{1+\mathrm{i}t}2}
\boldsymbol{X}  \Phi(\sigma)^{-\frac{1-\mathrm{i}t}2}\right) \sigma^{\frac{1-\mathrm{i}t}2}.  
\end{equation*}
An explicit average over $t$ produces the universal map.

Combining \eqref{eq:fawzi-renner} with \eqref{eq:fvdg}, if
$I(A:C| B)_\rho\leqslant\varepsilon$, then a suitable recovery channel
satisfies
\begin{equation}\label{eq:recovery-trace-bound}
\|\rho_{ABC}-(\mathrm{id}_A\otimes\mathcal R)(\rho_{AB})\|_1  \leqslant2\sqrt{1-\mathrm{e}^{-\varepsilon}}  \leqslant2\sqrt\varepsilon.  
\end{equation}

The recovered state in \eqref{eq:recovery-trace-bound} need not
itself be an exact Markov state. Consequently, small conditional
mutual information does not imply dimension-independent trace-norm
proximity to the set of exact Markov states. Recoverability,
proximity to the Markov set, and perturbative stability of the
direct-sum factors are distinct notions; support conditioning and
small eigenvalues can separate them sharply.

%=============================================================%
\section{Applications of saturation conditions}\label{sec:applications}%4
%=============================================================%

\subsection{The Holevo bound and accessible information}%4.1

For an ensemble $\{p_x,\rho_x^B\}$, form the classical--quantum
state
\begin{equation}\label{eq:cq-state}
\omega_{XB}=\sum_xp_x|x\rangle  \langle x|_X\otimes\rho_x^B.  
\end{equation}
A measurement channel $\mathcal M_{B\to Y}$ produces a classical outcome
$Y$. Data processing gives Holevo's bound
\begin{equation*}
I(X:Y)_{(\mathrm{id}\otimes\mathcal M)(\omega)}  \leqslant I(X:B)_\omega  =S\left(\sum_xp_x\rho_x\right)-\sum_xp_xS(\rho_x)  =\chi.  
\end{equation*}
This is the standard upper bound on accessible information
\cite{Holevo1973}.

If equality is attained for an ensemble with positive prior
probabilities, Petz sufficiency gives a preparation channel that
recovers every $\rho_x$ from the classical measurement outcome.
Composing measurement and preparation yields an
entanglement-breaking channel that fixes the entire ensemble.
Applying that channel twice broadcasts the states; the
no-broadcasting theorem then implies that the $\rho_x$ commute
\cite{BarnumCavesFuchsJozsaSchumacher1996}. Conversely, commuting
states are simultaneously diagonalizable, and measurement in a
common eigenbasis attains the Holevo quantity. Thus
\begin{equation}\label{eq:holevo-equality}
I_{\mathrm{acc}}=\chi \iff  [\rho_x,\rho_{x'}]=0  \quad\text{for all }x,x'  
\end{equation}
after discarding zero-probability letters.

Perfect discrimination is a stronger special case: it requires
pairwise orthogonal supports, not merely commutativity.

\subsection{Quantum error correction and coherent information}%4.2

Let $\mathcal N:A\to B$ be a channel and let $|\psi\rangle_{RA}$ purify an
input state $\rho_A$. The coherent information is
\begin{equation*}
I_c(\rho,\mathcal N)  :=S(B)_{(\mathrm{id}_R\otimes\mathcal N)(\psi)}    -S(RB)_{(\mathrm{id}_R\otimes\mathcal N)(\psi)}.  
\end{equation*}
For a Stinespring isometry $A\to BE$, the global state on $RBE$ is
pure and
\begin{equation}\label{eq:coherent-decoupling}
I_c(\rho,\mathcal N)=S(\rho)-I(R:E).  
\end{equation}
Hence $I_c(\rho,\mathcal N)\leqslant S(\rho)$, with equality exactly when the
reference $R$ is uncorrelated with the environment $E$. This
decoupling condition is equivalent to reversibility of $\mathcal N$ on
$\mathrm{supp}\rho$ \cite{SchumacherNielsen1996}.

For a code projector $\boldsymbol{P}$ and Kraus operators $\boldsymbol{E}_a$ of $\mathcal N$, perfect
correction of every code state is equivalent to the Knill--Laflamme
conditions
\begin{equation}\label{eq:knill-laflamme}
\boldsymbol{PE}_a^\dagger \boldsymbol{E}_b\boldsymbol{P}=\alpha_{ab}\boldsymbol{P}  
\end{equation}
for a positive matrix $(\alpha_{ab})$ \cite{KnillLaflamme1997}.
Choosing the maximally mixed code state as the Petz reference
produces the transpose recovery channel, which is exact under
\eqref{eq:knill-laflamme} and near-optimal in several approximate
settings \cite{BarnumKnill2002}. Thus coherent-information
saturation, environmental decoupling, algebraic correctability, and
exact recovery are four forms of the same equality mechanism.

\subsection{Squashed entanglement}%4.3

The squashed entanglement of $\rho_{AB}$ is
\begin{equation*}
E_{\mathrm{sq}}(A:B)_\rho  :=\tfrac12\inf_{\rho_{ABE}:\mathrm{Tr}_E[\rho_{ABE}]=\rho_{AB}}  I(A:B| E)_\rho.  
\end{equation*}
It is additive on tensor products and monogamous
\cite{ChristandlWinter2004}. If the infimum is attained at zero, the
extension is Markov across $A-E-B$. Tracing the Markov decomposition
over $E$ expresses $\rho_{AB}$ as a convex combination of product
states, so $\rho_{AB}$ is separable.

For a general state $\rho_{AB}$, however, the infimum need not be
attained by any finite-dimensional extension; it may only be approached
using extensions of increasing dimension.
Faithfulness therefore requires a quantitative argument, not only
the exact structure theorem. Brand\~ao, Christandl, and Yard proved
that $E_{\mathrm{sq}}(A:B)=0$ if and only if $\rho_{AB}$ is
separable and obtained a dimension-dependent lower bound in an
operational distinguishability norm
\cite{BrandaoChristandlYard2011}; Li and Winter developed related
lower bounds through relative entropy and recovery ideas
\cite{LiWinter2014}. Approximate SSA saturation is the bridge
between a small entanglement measure and approximate separability.

\subsection{Thermodynamic reversibility}%4.4

For a Hamiltonian $\boldsymbol{H}$ and inverse temperature $\beta>0$, let
\begin{equation*}
\gamma_\beta=\tfrac{\mathrm{e}^{-\beta \boldsymbol{H}}}{Z_\beta},
\qquad  F_\beta(\rho)=\mathrm{Tr}[\rho \boldsymbol{H}]-\beta^{-1}S(\rho).
\end{equation*}
The Gibbs variational principle gives the exact identity
\begin{equation}\label{eq:free-energy-relative-entropy}
F_\beta(\rho)-F_\beta(\gamma_\beta)  =\beta^{-1}D(\rho||\gamma_\beta).  
\end{equation}
If a Gibbs-preserving channel $\Phi$ is applied, data processing
makes the nonequilibrium free-energy difference nonincreasing.
Equality holds for a state $\rho$ precisely when the Petz map for
the pair $(\rho,\gamma_\beta)$ recovers both $\rho$ and the Gibbs
state. Thermodynamic reversibility is therefore a sufficiency
statement for the relevant statistical pair, not merely equality of
two scalar free energies.

\subsection{Multipartite equalities and Markov networks}%4.5

The chain rule \eqref{eq:chainrule} propagates equality in both
directions:
\begin{equation*}
I(A:CD| B)=0  \iff   I(A:C| B)=I(A:D| BC)=0.  
\end{equation*}
Iterating this identity gives a hierarchy of local recovery
conditions. The resulting direct-sum decompositions cannot be chosen
independently; their classical block labels and tensor factors must
be compatible on overlaps.

For a pure state on $ABCD$, complementarity of entropy gives the
duality
\begin{equation} \label{eq:cmi-duality}
I(A:C| B)=I(A:C| D). 
\end{equation}
Thus an equality condition may be transported across a purification.
This observation is useful in tensor-network models and holographic
settings, but holographic entropy inequalities beyond strong
subadditivity require special state classes and are not universal
quantum inequalities \cite{BaoNezamiOoguriStoicaSullyWalter2015}.

On a one-dimensional chain $A_1\cdots A_n$, the exact conditions
\begin{equation*}
I(A_1\cdots A_{k-1}:A_{k+1}\cdots A_n| A_k)=0  
\end{equation*}
permit reconstruction across each cut by a local recovery channel.
Approximate versions underlie rigorous links between conditional
mutual information, Gibbs states, and tensor-network approximation.
Care is needed: a collection of small local conditional mutual
informations need not automatically stabilize one global direct-sum
decomposition without additional consistency or spectral
assumptions.

\subsection{Infinite systems and quantum field theory}%4.6

In infinite dimensions, von Neumann entropy can be infinite even
when relative entropy is finite. Energy constraints are normally
required for dimension-free continuity estimates, and the
finite-dimensional direct-sum theorem must be replaced by a von
Neumann algebraic sufficiency theorem. In relativistic quantum field
theory, local observable algebras are typically type III, so spatial
density matrices and their bare entropies are not available.
Relative entropy and modular operators remain meaningful and supply
the correct formulation of monotonicity and equality.

Vacuum-subtracted entropy bounds and the quantum focusing program
illustrate how relative-entropy monotonicity enters field-theoretic
and gravitational arguments
\cite{Casini2008,BoussoFisherLeichenauerWall2016}. These
applications do not justify importing a finite-dimensional
tensor-factor equality theorem without checking the algebraic
setting and the renormalization prescription.

%==========================================================%
\section{Conclusions and open problems}\label{sec:conclusion}%5
%==========================================================%

The principal entropy inequalities form one coherent mechanism.
Subadditivity is positivity of the relative entropy from the product
of the marginals. The Araki--Lieb inequality follows from
subadditivity after purification. Strong subadditivity is data
processing for a partial trace. Once those reductions are made
correctly, the equality cases follow from the equality theorem
appropriate to the proof: Klein's strictness for subadditivity,
product purification for Araki--Lieb, and Petz sufficiency for
strong subadditivity.

The structural theorem for $I(A:C| B)=0$ adds the missing
algebraic content. The conditioning system is a direct sum of tensor
products; within each classical block, one tensor factor carries the
$A$ correlations and the other carries the $C$ correlations. This
statement explains both the classical limit and the genuinely
quantum examples. Approximate recovery retains the operational
conclusion that the state can be reconstructed with high fidelity,
but it does not by itself stabilize a unique exact decomposition.

Several problems remain open, or their resolution depends on
the specific hypotheses and setting.

\begin{enumerate}
\item \emph{Optimal stability.} It is important to determine when small conditional mutual information implies proximity to an exact Markov state in a physically relevant norm, with constants controlled by local dimension, a spectral gap, locality, or an energy bound.

\item \emph{Compatible multipartite decompositions.} Simultaneous saturation of overlapping strong-subadditivity inequalities imposes compatibility conditions among the block algebras. A general and usable classification is more subtle than repeated application of the tripartite theorem.

\item \emph{Other divergences.} Equality and recoverability for measured, sandwiched R\'enyi, and other quantum divergences need hypotheses tailored to each divergence. One should not assume that the Umegaki-relative-entropy proof or the Petz map transfers unchanged.

\item \emph{Infinite-dimensional and algebraic systems.} Lower semicontinuity, modular theory, and energy constraints replace compactness and matrix support calculus. Identifying the correct equality structure for operationally important quantum field theory states remains a significant problem.

\item \emph{Higher-order inequalities.} Non-Shannon classical inequalities and holographic entropy cones contain valid constraints beyond the basic Shannon cone, but their equality sets and operational interpretations are only partially understood \cite{MakarychevMakarychevRomashchenkoVereshchagin2002,BaoNezamiOoguriStoicaSullyWalter2015}.
\end{enumerate}

The methodological lesson is stable across these settings. When an
entropy inequality is used, one should identify the divergence or
convexity principle that proves it, the exact algebraic condition
that makes the proof tight, and the recovery statement that survives
when the defect is small. Those three questions turn entropy
inequalities from formal estimates into a practical language for
independence, reversibility, coding, thermodynamics, and quantum
correlations.

\appendix

%================================================================%
\section{Entropy identities and proof details}\label{app:entropy-details}%A
%================================================================%

\subsection{Schmidt decomposition and complementary entropy}%A1

Let $|\psi_{AB}\rangle$ be a pure state. Its Schmidt decomposition is
\begin{equation*}
|\psi_{AB}\rangle  =\sum_{j=1}^r\sqrt{\lambda_j}    |u_j\rangle_A|v_j\rangle_B,   \qquad \lambda_j>0,   \qquad \sum_j\lambda_j=1.  
\end{equation*}
The reduced states are
\begin{equation*}
\rho_A=\sum_j\lambda_j|u_j\rangle \langle u_j|,  \qquad   \rho_B=\sum_j\lambda_j|v_j\rangle \langle v_j|.
\end{equation*}
They have the same nonzero spectrum and therefore
\begin{equation*}
S(A)_\psi=S(B)_\psi.  
\end{equation*}
More generally, if a state is pure on a multipartite system and
$X^c$ denotes the complementary subsystem, then
\begin{equation*}
S(X)=S(X^c).  
\end{equation*}
This elementary identity is the reason purification transports
subadditivity into the Araki--Lieb inequality and transports one
conditional-mutual-information equality into its dual form
\eqref{eq:cmi-duality}.

A purification of a state $\rho_A$ may be constructed from its
eigenbasis as
\begin{equation*}
|\psi_{AR}\rangle=\sum_j\sqrt{\lambda_j}|u_j\rangle_A|j\rangle_R.
\end{equation*}
Any two purifications with the same purifying dimension are related
by an isometry on the purifying system. This uniqueness up to
isometry is the precise tool used in the necessity part of the
Araki-Lieb equality theorem.

\subsection{Entropy of block-diagonal states}%A2

Suppose the Hilbert space is an orthogonal direct sum
$\mathcal H=\bigoplus_j\mathcal H_j$ and
\begin{equation*}
\rho=\bigoplus_jp_j\rho_j,  \qquad p_j\geqslant0,  \qquad \sum_jp_j=1, 
\end{equation*}
with normalized states $\rho_j$ on $\mathcal H_j$. The spectrum of the
$j$th block is $p_j$ times the spectrum of $\rho_j$, so
\begin{align}
S(\rho)    &=-\sum_{j,k}p_j\lambda_{jk}\log(p_j\lambda_{jk})\notag\\
&=H(\boldsymbol{p})+\sum_jp_jS(\rho_j).
\label{eq:block-entropy}
\end{align}
This formula is used repeatedly in equality calculations. In
particular, substitute the Markov form
\eqref{eq:markov-state-decomposition} into the four entropies
defining conditional mutual information. Every term $H(p)$ cancels,
as do the average block entropies, leaving zero.

For the classical--quantum state
\begin{equation*}
\omega_{XA}=\sum_xp_x|x\rangle \langle x|\otimes\rho_x,
\end{equation*}
equation \eqref{eq:block-entropy} becomes
\begin{equation*}
S(XA)_\omega=H(\boldsymbol{p})+\sum_xp_xS(\rho_x).  
\end{equation*}
The marginal entropy $S(X)=H(\boldsymbol{p})$ and the identity
\begin{equation*}
I(X:A)_\omega  =S\left(\sum_xp_x\rho_x\right)-\sum_xp_xS(\rho_x)
\end{equation*}
then recover the Holevo quantity. Subadditivity gives
\begin{equation*}
H(\boldsymbol{p})+\sum_xp_xS(\rho_x)=S(XA)\leqslant H(\boldsymbol{p})+S(\bar\rho).
\end{equation*}
After canceling $H(\boldsymbol{p})$, this is the concavity lower bound. The upper
mixing bound is equivalent to $S(X| A)_\omega\geqslant0$, or
$I(X:A)_\omega\leqslant H(\boldsymbol{p})$, and follows from the Holevo bound for the
classical label.

\subsection{Equality in the upper mixing bound}%A3

The difference between the right and left sides of
\eqref{eq:entropy-mixing-upper} is the conditional entropy $S(X|
A)_\omega$. Because $X$ is classical, this quantity is nonnegative.
It vanishes if and only if $X$ can be read from $A$ without error
and without disturbing the cq state. A perfect reading measurement
exists precisely when the supports of the positively weighted
$\rho_x$ are pairwise orthogonal. Hence
\begin{equation*}
S(\bar\rho)=H(\boldsymbol{p})+\sum_xp_xS(\rho_x)\iff  \rho_x\rho_{x'}=0  \quad(x\neq x',\ p_xp_{x'}>0). 
\end{equation*}
This equality criterion is stronger than commutativity. Orthogonal
states commute, but commuting density operators may overlap in their
common eigenbasis.

\subsection{Trace norm and eigenvalue perturbations}%A4

Let $\boldsymbol{A}$ and $\boldsymbol{B}$ be Hermitian $d\times d$ matrices, and arrange their
eigenvalues in nonincreasing order. The trace-norm eigenvalue
perturbation inequality is
\begin{equation}\label{eq:mirsky}
\sum_{j=1}^d|\lambda_j(\boldsymbol{A})-\lambda_j(\boldsymbol{B})|  \leqslant\|\boldsymbol{A}-\boldsymbol{B}\|_1.  
\end{equation}
One proof writes the Jordan decomposition $\boldsymbol{A}-\boldsymbol{B}=\boldsymbol{P}-\boldsymbol{Q}$, where
$\boldsymbol{P},\boldsymbol{Q}\geqslant0$ and $\boldsymbol{PQ}=0$, and sets $\boldsymbol{X}=\boldsymbol{A}+\boldsymbol{Q}=\boldsymbol{B}+\boldsymbol{P}$. Weyl monotonicity gives
$\lambda_j(\boldsymbol{A}),\lambda_j(\boldsymbol{B})\leqslant\lambda_j(\boldsymbol{X})$. Therefore
\begin{eqnarray*}
  \sum_j|\lambda_j(\boldsymbol{A})-\lambda_j(\boldsymbol{B})|
  &\leqslant& \sum_j(2\lambda_j(\boldsymbol{X})-\lambda_j(\boldsymbol{A})-\lambda_j(\boldsymbol{B}))\\
  &=&2\mathrm{Tr}[\boldsymbol{X}]-\mathrm{Tr}[\boldsymbol{A}]-\mathrm{Tr}[\boldsymbol{B}]\\
  &=&\mathrm{Tr}[\boldsymbol{P}]+\mathrm{Tr}[\boldsymbol{Q}]
   =\|\boldsymbol{A}-\boldsymbol{B}\|_1.
\end{eqnarray*}
This is the reduction used to pass from classical entropy continuity
to quantum entropy continuity.

For probability vectors $p,q$ with total variation distance
$T=\frac12\|p-q\|_1$, the sharp entropy difference is attained by
moving mass between a point mass and the distribution
\begin{equation*}
\left(1-T,\tfrac{T}{d-1},\ldots,\tfrac{T}{d-1}\right).
\end{equation*}
Its entropy is $h_2(T)+T\log(d-1)$, which explains both terms in
\eqref{eq:fannes-audenaert}. Audenaert's theorem proves that no
other pair produces a larger gap \cite{Audenaert2007}.

\subsection{Equivalent formulations of strong subadditivity}%A5

Strong subadditivity has several forms that are useful in different
proofs. The conditional-entropy form is
\begin{equation*}
S(A| BC)\leqslant S(A| B).  
\end{equation*}
Replacing $C$ by a classical register encoding an ensemble proves
concavity of conditional entropy:
\begin{equation}\label{eq:conditional-concavity}
S(A| B)_{\sum_xp_x\rho^x}
\geqslant\sum_xp_xS(A| B)_{\rho^x}.
\end{equation}

Purifying $ABC$ to $ABCD$ and using complementary entropies converts
SSA to weak monotonicity,
\begin{equation*}
S(A| B)+S(A| C)\geqslant0.
\end{equation*}
Conversely, weak monotonicity applied after a purification gives
SSA. The equivalence is useful because equality in one orientation
may be easier to interpret after passing to the complementary
system.

Submodularity is another equivalent notation. For overlapping
subsystems $X$ and $Y$,
\begin{equation*}
S(X)+S(Y)\geqslant S(X\cap Y)+S(X\cup Y),  
\end{equation*}
provided the intersections and unions refer to tensor factors of one
global state. Taking $X=AB$ and $Y=BC$ gives SSA. The set-theoretic
notation is convenient for entropy vectors, but it should not
obscure that quantum conditional entropy can be negative.

%=======================================================================%
\section{Recovery maps and equality: technical details}\label{app:recovery-details}%B
%=======================================================================%

\subsection{The Petz map on supports}%B1

The formula \eqref{eq:petz-map} is easiest to verify on the
supported algebra. Let $\boldsymbol{P}$ be the support projection of
$\Phi(\sigma)$. If $\boldsymbol{X}=\boldsymbol{PXP}$, then complete positivity follows by
composing three completely positive maps: conjugation by
$\Phi(\sigma)^{-\frac12}$, the adjoint $\Phi^*$, and conjugation by
$\sigma^{\frac12}$. Moreover,
\begin{align*}
\mathrm{Tr}\Big[\mathcal R_{\sigma,\Phi}^{\mathrm P}(\boldsymbol{X})\Big]  &= \mathrm{Tr}\Big[\Phi^*\!\left(\Phi(\sigma)^{-\frac12}\boldsymbol{X}\Phi(\sigma)^{-\frac12}
     \right)\sigma\Big]\\
&= \mathrm{Tr}\Big[
       \Phi(\sigma)^{-\frac12}\boldsymbol{X}\Phi(\sigma)^{-\frac12}
       \Phi(\sigma) \Big]\\
&= \mathrm{Tr}[\boldsymbol{X}].
\end{align*}
Thus the map is trace preserving on $\boldsymbol{P}\mathcal L(\mathcal H)\boldsymbol{P}$. To obtain a
channel on the whole input space, choose any state $\tau$ on the
output and set
\begin{equation*}
\widehat{\mathcal R}(\boldsymbol{X}) =\mathcal R^{\mathrm P}(\boldsymbol{PXP})+\mathrm{Tr}[(\mathbb I-\boldsymbol{P})\boldsymbol{X}]\tau.
\end{equation*}
The extension does not affect recovery of $\Phi(\rho)$ or
$\Phi(\sigma)$ because both outputs are supported in $\boldsymbol{P}$.

Substituting $\boldsymbol{X}=\Phi(\sigma)$ in \eqref{eq:petz-map} gives
\begin{equation*}
\mathcal  R_{\sigma,\Phi}^{\mathrm P}(\Phi(\sigma)) =\sigma^{\frac12}\Phi^*(\boldsymbol{P})\sigma^{\frac12}=\sigma,
\end{equation*}
where the last equality holds on $\mathrm{supp}[\sigma]$. Thus only recovery
of $\rho$ is a nontrivial condition in Petz's theorem.

\subsection{Specialization to partial trace}%B2

Let $\Phi=\mathrm{Tr}_C$ and $\sigma_{ABC}=\rho_A\otimes\rho_{BC}$. Then
\begin{equation*}
\Phi(\sigma)=\rho_A\otimes\rho_B,  \qquad   \Phi^*(\boldsymbol{X}_{AB})=\boldsymbol{X}_{AB}\otimes \mathbb I_C.
\end{equation*}
Inserting these identities into \eqref{eq:petz-map} gives
\begin{eqnarray*}
\mathcal R_{\sigma,\Phi}^{\mathrm P}(\boldsymbol{X}_{AB})
  &=&(\rho_A^{\frac12}\otimes\rho_{BC}^{\frac12})
    (\rho_A^{-\frac12}\otimes\rho_B^{-\frac12}\otimes \mathbb I_C)
    (\boldsymbol{X}_{AB}\otimes\mathbb I_C)\\
  &&\quad\times    (\rho_A^{-\frac12}\otimes\rho_B^{-\frac12}\otimes \mathbb I_C)
    (\rho_A^{\frac12}\otimes\rho_{BC}^{\frac12})\\
  &=&(\mathrm{id}_A\otimes\mathcal R_{B\to BC}^{\mathrm P})(\boldsymbol{X}_{AB}),
\end{eqnarray*}
with $\mathcal R_{B\to BC}^{\mathrm P}$ as in \eqref{eq:petz-ssa}. This
calculation fixes the orientation: tracing out $C$ leads to recovery
of $C$ from $B$. Tracing out $A$ produces the dual map that recovers
$A$ from $B$.

\subsection{Sufficiency of the Markov decomposition}%B3

Suppose $\rho_{ABC}$ has the form
\eqref{eq:markov-state-decomposition}. Its relevant marginals are
\begin{align*}
\rho_{AB} &=\bigoplus_jp_j\rho_{Ab_j^L}^{(j)}\otimes\rho_{b_j^R}^{(j)},\\
\rho_{BC} &=\bigoplus_jp_j\rho_{b_j^L}^{(j)}\otimes\rho_{b_j^RC}^{(j)},\\
\rho_B &=\bigoplus_jp_j\rho_{b_j^L}^{(j)}\otimes\rho_{b_j^R}^{(j)}.
\end{align*}
Using \eqref{eq:block-entropy} and additivity of entropy on tensor
products,
\begin{align*}
S(ABC) &=H(\boldsymbol{p})+\sum_jp_j\bigl(S(Ab_j^L)_{\rho^{(j)}}+S(b_j^RC)_{\rho^{(j)}}\bigr),\\
S(AB)  &=H(\boldsymbol{p})+\sum_jp_j\bigl(S(Ab_j^L)_{\rho^{(j)}}+S(b_j^R)_{\rho^{(j)}}\bigr),\\
S(BC) &=H(\boldsymbol{p})+\sum_jp_j\bigl(S(b_j^L)_{\rho^{(j)}}+S(b_j^RC)_{\rho^{(j)}}\bigr),\\
S(B) &=H(\boldsymbol{p})+\sum_jp_j\bigl(S(b_j^L)_{\rho^{(j)}}+S(b_j^R)_{\rho^{(j)}}\bigr).
\end{align*}
The four block contributions cancel exactly, proving $I(A:C|B)=0$. This direction of the structure theorem is elementary. The
converse is the substantive operator-algebraic statement.

\subsection{Why the direct sum appears}%B4

Let $\mathcal T$ be the channel on $B$ obtained by tracing $C$ after an
exact recovery map. On the states relevant to the Markov condition,
$\mathcal T$ acts as the identity. The fixed operators of a
finite-dimensional unital completely positive map form, after the
appropriate similarity transformation in the nonunital case, a
finite-dimensional $C^*$-algebra. Every such algebra has a
representation
\begin{equation*}
\mathcal A  \cong\bigoplus_j\mathrm L(\mathcal H_{b_j^L})\otimes \mathbb I_{b_j^R}.
\end{equation*}
Its commutant has the complementary form
\begin{equation*}
\mathcal A'   \cong\bigoplus_j \mathbb I_{b_j^L}\otimes\mathrm L(\mathcal H_{b_j^R}).
\end{equation*}
The $A$-dependent operators generated from $\rho_{AB}$ lie in one
algebra, while the recovered $C$-dependence lies in the commutant.
This complementary pair of algebras is the conceptual origin of the
tensor factors $b_j^L$ and $b_j^R$; the center of the algebra
produces the classical block label $j$. Hayden, Jozsa, Petz, and
Winter turn this fixed-point picture into the state decomposition
\eqref{eq:markov-state-decomposition}
\cite{HaydenJozsaPetzWinter2004}.

\subsection{A factorization criterion}%B5

For faithful states define
\begin{equation*}
\boldsymbol{M}  :=\rho_{AB}^{\frac12}\rho_B^{-\frac12}\rho_{BC}^{\frac12},  \label{eq:markov-M}
\end{equation*}
where identities on missing tensor factors are understood. Exact
Markov states satisfy
\begin{equation}\label{eq:markov-MM}
\rho_{ABC}=\boldsymbol{MM}^\dagger=\boldsymbol{M}^\dagger \boldsymbol{M}. 
\end{equation}
Thus $\boldsymbol{M}$ is normal on the support relevant to the state. Conversely,
the two factorizations in \eqref{eq:markov-MM} imply the logarithmic
modular relations associated with equality in strong subadditivity.
This criterion avoids complex powers in the statement and is useful
for direct matrix checks \cite{Zhang2013}. It must nevertheless be
applied with support inverses; replacing them by ordinary inverses
when $\rho_B$ is singular changes the assertion.

%============================================================================================%
\section{Continuity bounds and Lambert \texorpdfstring{$W$}{W}: Further analysis}\label{app:continuity-details}%C
%============================================================================================%

\subsection{The full family of H\"{o}lder envelopes}%C1

The exact scalar modulus \eqref{eq:scalar-exact-modulus} yields more
than the square-root estimate. Let $0<\alpha<1$. Note that, on $(0,1)$,
\begin{equation*}
\tfrac{\eta(x)}{x^\alpha} =-x^{1-\alpha}\log x.
\end{equation*}
The right side is maximized at
$x_\alpha=\exp\left(-\tfrac1{1-\alpha}\right)$, which lies in $(0,\frac12)$. For $1>x>0$, it holds that
$$
\tfrac{\eta(x)}{x^\alpha}\leqslant -x^{1-\alpha}_\alpha\log x_\alpha=\tfrac1{\mathrm{e}(1-\alpha)} \iff \eta(x)\leqslant \tfrac1{\mathrm{e}(1-\alpha)}x^\alpha.
$$
Therefore, via $c=\min(|a-b|,1-|a-b|)$ for $a,b\in[0,1]$,
\begin{equation}
  |\eta(a)-\eta(b)|\leqslant \eta(c)
  \leqslant\tfrac1{\mathrm{e}(1-\alpha)}c^\alpha  \leqslant\tfrac1{\mathrm{e}(1-\alpha)}|a-b|^\alpha.
  \label{eq:holder-family}
\end{equation}
The constant is sharp for the chosen exponent. At $\alpha=\frac12$,
equation \eqref{eq:holder-family} gives $\frac2{\mathrm{e}}$, recovering
\eqref{eq:scalar-holder}. As $\alpha\uparrow1$, the constant
diverges, which records the failure of Lipschitz continuity at zero.

This family corrects two tempting but inaccurate descriptions of the
square-root estimate. First, exponent $\frac12$ is not the largest
possible H\"{o}lder exponent. Second, a square-root modulus is
asymptotically larger, not smaller, than the exact
$x\log\frac1x$ behavior. Its advantage is algebraic
simplicity, especially when $\delta$ itself arises as a square of a
norm or a fidelity defect.

\subsection{Lambert branches and endpoint inversion}%C2

Write $r=\eta(x)=-x\log x$ and put $u=\log x$. Then
\begin{equation*}
u\mathrm{e}^u=-r,  \qquad  u=W_k(-r),  \qquad   x=\exp(W_k(-r)).
\end{equation*}
For $0<r<\mathrm{e}^{-1}$, the principal branch $W_0$ produces the large
root $x_+(r)\in(\mathrm{e}^{-1},1)$ and the lower branch $W_{-1}$ produces
the small root $x_-(r)\in(0,\mathrm{e}^{-1})$. Confusing the two branches
reverses the operational meaning of an entropy budget: small error
probabilities require $W_{-1}$.

The derivative formula
\begin{equation*}
W_k'(z)=\tfrac{W_k(z)}{z(1+W_k(z))}
\end{equation*}
shows a square-root singularity at $z=-\mathrm{e}^{-1}$. At the other
endpoint,
\begin{equation*}
W_{-1}(-r)  =\log r-\log|\log r|   +O\left(\tfrac{\log|\log r|}{|\log r|}\right)
\end{equation*}
as $r\downarrow0$. Hence
\begin{equation*}
x_-(r)  =\exp(W_{-1}(-r))  =-\tfrac{r}{W_{-1}(-r)}  \sim\tfrac{r}{|\log r|}.
\end{equation*}
The logarithmic denominator is precisely the feature lost by a
coarse H\"{o}lder inversion.

\subsection{Continuity of Lambert \texorpdfstring{$W$}{W}}%C3

The following Figure~\ref{fig:eta} reminds us that $\eta$ maps $[0,1]$ onto
$[0,\mathrm{e}^{-1}]$ and is strictly increasing on $[0,\mathrm{e}^{-1}]$ and strictly
decreasing on $[\mathrm{e}^{-1},1]$.
\begin{figure}[ht]
\centering
\includegraphics[width=0.6\textwidth]{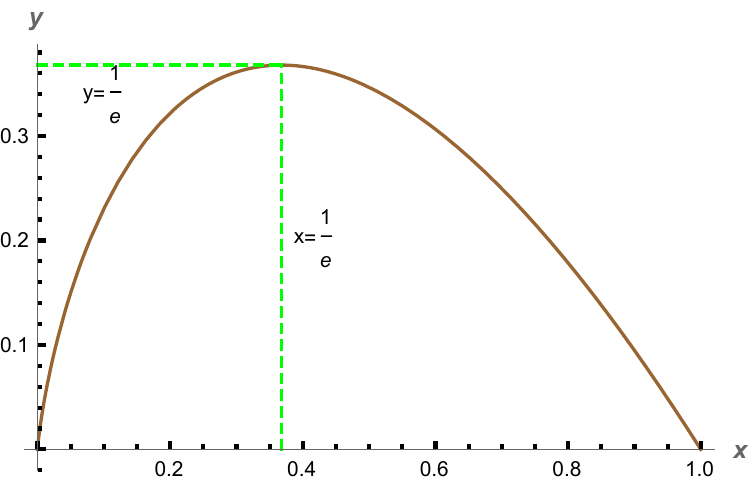}
\caption{The function $\eta(x)=-x\log x$ on $[0,1]$, with the
convention $0\log0:=0$. Its maximum is $\mathrm{e}^{-1}$ at $x=\mathrm{e}^{-1}$.}
\label{fig:eta}
\end{figure}
Consequently, for each $r\in(0,\mathrm{e}^{-1})$
the equation $x\log x = -r$ has exactly two solutions, one in
$(0,\mathrm{e}^{-1})$ and another in $(\mathrm{e}^{-1},1)$. These solutions are
expressed via the Lambert $W$ branches:
\begin{eqnarray*}
x\log x &=& (\log x)\mathrm{e}^{\log x} = -r\Longrightarrow \\
\log x &=& W_k(-r) \Longrightarrow x = \mathrm{e}^{W_k(-r)},\qquad k\in\{0,-1\}.
\end{eqnarray*}
Since $W_0(-r) > -1 > W_{-1}(-r)$ for $r\in(0,\mathrm{e}^{-1})$, we have the
dual representation
\begin{equation}\label{eq:tworep}
x = \begin{cases}
\mathrm{e}^{W_{0}(x\log x)}, & \text{if } x\in [\mathrm{e}^{-1},1),\\[2pt]
\mathrm{e}^{W_{-1}(x\log x)}, & \text{if } x\in (0,\mathrm{e}^{-1}].
\end{cases}
\end{equation}
Identity \eqref{eq:tworep} is the bridge that translates our Lambert
$W$ inequalities into a statement about $\eta$.

Let
\begin{equation*}
I=[-\tfrac1{\mathrm{e}},0),\qquad
\mu(t)=\mathrm{e}^{W_0(t)},\qquad \nu(t)=\mathrm{e}^{W_{-1}(t)}.
\end{equation*}
For $u,v>0$, define the optimal constants
\begin{equation*}
L_u:=\sup_{\substack{x,y\in I\\x\neq y}}
\frac{|\mu(x)-\mu(y)|}{|x-y|^u}\quad\text{and}\quad
l_v:=\inf_{\substack{x,y\in I\\x\neq y}}
\frac{|\nu(x)-\nu(y)|}{|x-y|^v},
\end{equation*}
Then the complete answer is
\begin{equation*}
L_u=
\begin{cases}
(\mathrm{e}-1)\mathrm{e}^{u-1},&0<u\leqslant \tfrac12,\\
+\infty,&u>\tfrac12,
\end{cases}
\quad\text{and}\quad
l_v=
\begin{cases}
0,&0<v\leqslant1,\\
\mathrm{e}^v\big(1-\tfrac1v\big)^v,&v>1.
\end{cases}
\end{equation*}
A finite upper estimate
$ |\mu(x)-\mu(y)|\leqslant L_u |x-y|^u$  exists exactly when $u\in(0,\frac12]$.
A nontrivial positive lower estimate
$|\nu(x)-\nu(y)|\geqslant l_v |x-y|^v$ exists exactly when $v>1$.

\begin{proof}[Proof of Theorem~\ref{th:W}]
The complete proof is separated into the following steps:
\begin{itemize}
\item [(1)] The sharp upper estimate for $\mu$. We may continuously extend $\mu$ to $0$ by
$\mu(0)=1$. Recall that $\mu(-\frac1{\mathrm{e}})=\frac1{\mathrm{e}}$. Suppose $x<y$, and put
$\tilde x=\mu(x)$ and $\tilde y=\mu(y)$. Then $\frac1{\mathrm{e}}\leqslant \tilde x<\tilde y<1$.
Since $t=\mu(t)\log \mu(t)$, we have $x=\tilde x\log \tilde x$ and $y=\tilde y\log \tilde y$.
\begin{eqnarray*}
y-x&=&\tilde y\log \tilde y-\tilde x\log \tilde x =\eta(\tilde x)-\eta(\tilde y)\\
&=& -\int^{\tilde y-\tilde x}_0 \eta'(\tilde x+s) {\rm d} s\\
&\geqslant& -\int^{\tilde y-\tilde x}_0 \eta'(\tfrac1{\mathrm{e}}+s) {\rm d}s\\
&=& \eta(\tfrac1{\mathrm{e}})-\eta(\tfrac1{\mathrm{e}}+\tilde y-\tilde x),
\end{eqnarray*}
where we used the fact that $-\eta'$ is increasing on $[\frac1{\mathrm{e}},1]$. Consequently,
\begin{eqnarray*}
\frac{\tilde y-\tilde x}{(y-x)^u}  \leqslant \frac{\tilde y-\tilde x}{[\eta(\tfrac1{\mathrm{e}})-\eta(\tfrac1{\mathrm{e}}+\tilde y-\tilde x)]^u}.
\end{eqnarray*}
Define $D(z)=\eta(\frac1{\mathrm{e}})-\eta(\frac1{\mathrm{e}}+z)$ for $0<z\leqslant 1-\frac1{\mathrm{e}}$. We need to maximize
\begin{equation*}
R_u(z)=\frac{z}{D(z)^u}.
\end{equation*}
We have $D'(z)=-\eta'(\frac1{\mathrm{e}}+z)=1+\log(\frac1{\mathrm{e}}+z)$. Because $D'(0)=0$ and $D'$ is concave, for $0\leqslant s\leqslant z$,
$$
D'(s)\geqslant \frac{s}{z}D'(z).
$$
It follows that
\begin{eqnarray*}
D(z)=\int_0^z D'(s) {\rm d}s \geqslant \int_0^z \frac{s}{z}D'(z){\rm d}s =\frac z2D'(z).
\end{eqnarray*}
Hence
$\frac{zD'(z)}{D(z)}\leqslant2$. Now
\begin{eqnarray*}
\frac{{\rm d}}{{\rm d}z}\log R_u(z) = \frac1z-u\frac{D'(z)}{D(z)}=
\frac1z
\left(1-u\frac{zD'(z)}{D(z)}\right).
\end{eqnarray*}
Thus, whenever $0<u\leqslant\frac12$,
\begin{eqnarray*}
\frac{{\rm d}}{{\rm d} z}\log R_u(z)
\geqslant
\frac{1-2u}{z}\geqslant0.
\end{eqnarray*}
Therefore $R_u$ is increasing, and its supremum occurs at
$z=1-\frac1{\mathrm{e}}$. At this endpoint,
$D(1-\frac1{\mathrm{e}})=\eta(\frac1{\mathrm{e}})-\eta(1)=\frac1{\mathrm{e}}$. Therefore
\begin{equation*}
L_u  =R_u(1-\tfrac1{\mathrm{e}})= \frac{1-\mathrm{e}^{-1}}{[D(1-\tfrac1{\mathrm{e}})]^u} =\mathrm{e}^u(1-\tfrac1{\mathrm{e}})=(\mathrm{e}-1)\mathrm{e}^{u-1}.
\end{equation*}
This proves
$$
|\mu(x)-\mu(y)| \leqslant (\mathrm{e}-1)\mathrm{e}^{u-1}|x-y|^u, \quad 0<u\leqslant\tfrac12.
$$
Take $x=-\frac1{\mathrm{e}}$ and $y\uparrow0$. Then $\mu(x)=\frac1{\mathrm{e}}, \mu(y)\to1$, and
$|x-y|\to\frac1e$. Thus
\begin{equation*}
\lim_{y\uparrow0}
\frac{|\mu(y)-\mu(-\tfrac1{\mathrm{e}})|}{|y+\tfrac1{\mathrm{e}}|^u}
= \frac{1-\mathrm{e}^{-1}}{(\mathrm{e}^{-1})^u} =(\mathrm{e}-1)\mathrm{e}^{u-1}.
\end{equation*}
Hence this constant cannot be decreased. If $0$ is added to the domain by continuity, equality occurs for
$\{x,y\}=\{-\frac1{\mathrm{e}},0\}$. Next, let us show that $u>\frac12$ is impossible. Let $x=-\frac1{\mathrm{e}}$ and $\mu(y)=\frac1{\mathrm{e}}+z$, where $z\downarrow0$. Since $\eta'(\frac1{\mathrm{e}})=0$ and $\eta''(\frac1{\mathrm{e}})=-\mathrm{e}$,
\begin{eqnarray*}
y+\tfrac1{\mathrm{e}} = \eta(\tfrac1{\mathrm{e}})-\eta(\tfrac1{\mathrm{e}}+z)=\tfrac{\mathrm{e}}2 z^2+o(z^2).
\end{eqnarray*}
Therefore
\begin{eqnarray*}
\frac{|\mu(y)-\mu(-\tfrac1{\mathrm{e}})|}{|y+\tfrac1{\mathrm{e}}|^u} = \frac{z}{(\frac{\mathrm{e}}2z^2+o(z^2))^u} \sim (\tfrac2{\mathrm{e}})^u z^{1-2u}.
\end{eqnarray*}
If $u>1/2$, then $1-2u<0$, so this tends to $+\infty$. Hence no finite $L_u$ exists. Equivalently, the local behavior at the branch point is
$$
\mu(-\tfrac1{\mathrm{e}}+t)-\tfrac1{\mathrm{e}} \sim \sqrt{\tfrac{2t}{\mathrm{e}}},
\quad t\downarrow0,
$$
which forces the maximal H\"{o}lder exponent to be $\frac12$.
\item[(2)] The sharp lower estimate for $\nu$. Extend $\nu$ continuously to $0$ by
$\nu(0)=0$. Suppose $-\frac1{\mathrm{e}}\leqslant x<y<0$, and set $h:=y-x>0$. Because $\nu$ is decreasing and convex,
we have
\begin{eqnarray*}
\nu(x)-\nu(y) =- \int_x^y \nu'(t){\rm d}t,
\end{eqnarray*}
where $-\nu'(t)>0$ is decreasing. Since $y<0\), we have $x<x-y$. Therefore,
\begin{eqnarray*}
\nu(x)-\nu(y) &=& -\int_0^{y-x} \nu'(x+s){\rm d}s\\
&\geqslant& -\int_0^{y-x} \nu'(x-y+s){\rm d}s=\nu(x-y)-\nu(0)\\
&=& \nu(x-y),
\end{eqnarray*}
where we used the fact that $-\nu'(t)>0$ is decreasing on $[0,y-x]$. Thus
\begin{eqnarray*}
\frac{\nu(x)-\nu(y)}{(y-x)^v} \geqslant \frac{\nu(-(y-x))}{(y-x)^v}.
\end{eqnarray*}
So it remains to minimize $\frac{\nu(-h)}{h^v}$. Let $z=\nu(-h)$. Then
$-h=z\log z$. Write $z=\mathrm{e}^{-A}$, where $A=-\log z$. Because $0<z\leqslant \frac1{\mathrm{e}}$, we have $A\geqslant1$.
Moreover, $h=-z\log z=A\mathrm{e}^{-A}$. Therefore
\begin{eqnarray*}
\frac{\nu(-h)}{h^v} = \frac{\mathrm{e}^{-A}}{(A\mathrm{e}^{-A})^v} = \frac{\mathrm{e}^{(v-1)A}}{A^v}.
\end{eqnarray*}
Define $\Phi_v(A)=\frac{\mathrm{e}^{(v-1)A}}{A^v}$ for $A\geqslant1$. Its logarithmic derivative is
\begin{eqnarray*}
\frac{{\rm d}}{{\rm d}A}\log\Phi_v(A) = v-1-\frac vA
\end{eqnarray*}
If $v>1$, there is a unique critical point $A_v=\frac{v}{v-1}>1$. The derivative is negative for $1\leqslant A<A_v$ and positive for $A>A_v$, so this is the global minimum. Hence
\begin{eqnarray*}
l_v = \Phi_v(\tfrac{v}{v-1}) =\tfrac{
\exp((v-1)\frac{v}{v-1})}{(\tfrac{v}{v-1})^v}=\mathrm{e}^v(\tfrac{v-1}{v})^v.
\end{eqnarray*}
Thus $l_v=\mathrm{e}^v(1-\tfrac1v)^v$ for $v>1$. The sharp inequality is therefore
$$
|\nu(x)-\nu(y)| \geqslant  \mathrm{e}^v(1-\tfrac1v)^v|x-y|^v,
\quad v>1.
$$
Let $A_v=\frac{v}{v-1}$ and $h_v=A_v\mathrm{e}^{-A_v}  = \frac{v}{v-1}\exp(-\frac{v}{v-1})$. Then
$\nu(-h_v)=\mathrm{e}^{-A_v} = \exp(-\tfrac{v}{v-1})$. If $0$ is included by continuity, the pair
$x=-h_v$ and $y=0$ gives equality:
$$
\tfrac{\nu(-h_v)-\nu(0)}{h_v^v}=(\tfrac{\mathrm{e}(v-1)}v)^v.
$$
On the original half-open interval, take $y_\varepsilon=-\varepsilon$ and $x_\varepsilon=-h_v-\varepsilon$. For sufficiently small $\varepsilon>0$, these points belong to $I=[-\frac1{\mathrm{e}},0)$, and
\begin{eqnarray*}
\lim_{\varepsilon\downarrow0}
\frac{|\nu(x_\varepsilon)-\nu(y_\varepsilon)|}{|x_\varepsilon-y_\varepsilon|^v} = \mathrm{e}^v(1-\tfrac1v)^v.
\end{eqnarray*}
Therefore the constant cannot be increased. Next, we show that $0<v\leqslant1$ is impossible.
For $0<v\leqslant1$,
$$
\frac{\nu(-h)}{h^v} = \frac{\mathrm{e}^{(v-1)A}}{A^v},\quad h=A\mathrm{e}^{-A}.
$$
As $A\to\infty$, equivalently $h\downarrow0$:
\begin{itemize}
\item If $0<v<1$, then $v-1<0$, and $\frac{\mathrm{e}^{(v-1)A}}{A^v}\to0$.
\item If $v=1$, then $\frac{\nu(-h)}h =\frac1A\to0$.
\end{itemize}
Hence $\inf_{x\neq y}
\frac{|\nu(x)-\nu(y)|}{|x-y|^v}=0$ for every $0<v\leqslant1$. No positive lower-bound constant exists.
This reflects the asymptotic flattening
$$
\nu(-h)= \mathrm{e}^{W_{-1}(-h)} \sim \tfrac{h}{\log(h^{-1})}, \quad h\downarrow0.
$$
For $v=1$, the extra logarithmic denominator destroys every positive linear lower bound. For $v>1$, however,
$$
\tfrac{\nu(-h)}{h^v} \sim \tfrac{h^{1-v}}{\log(h^{-1})}\to+\infty,
$$
so a positive global lower constant becomes possible.
\item[(3)] We show that $|\mu(x)-\mu(y)|\geqslant |\nu(x)-\nu(y)|$ on $[-\frac1{\mathrm{e}},0)$. Assume $x<y$
in $[-\tfrac1{\mathrm{e}},0)$.  Because $\mu$ is increasing and $\nu$
decreasing,
$$
|\mu(x)-\mu(y)|=\mu(y)-\mu(x),\qquad
|\nu(x)-\nu(y)|=\nu(x)-\nu(y).
$$
Thus the desired inequality is equivalent to
$$
\mu(y)-\mu(x)\geqslant\nu(x)-\nu(y) \Longleftrightarrow
\mu(y)+\nu(y)\geqslant\mu(x)+\nu(x),
$$
which is exactly reduced to the statement that $s(t)=\mu(t)+\nu(t)$ is
increasing. Finally, we show it is true. Indeed,
the functions $\mu$ and $\nu$ are differentiable on
$(-\tfrac1{\mathrm{e}},0)$ with
$$
\mu'(t)=\frac{1}{1+W_{0}(t)},\qquad
\nu'(t)=\frac{1}{1+W_{-1}(t)} .
$$
Since $W_{0}(t)>-1>W_{-1}(t)$ for $t\in(-\tfrac1{\mathrm{e}},0)$, we have
$\mu'(t)>0$ and $\nu'(t)<0$.  However, a direct computation
gives
$$
s'(t)=\frac{1}{1+W_{0}(t)}+\frac{1}{1+W_{-1}(t)}
     =\frac{1}{u_t}-\frac{1}{v_t},
$$
where $u_t:=1+W_{0}(t)>0$ and $v_t:=-1-W_{-1}(t)>0$.  From the
defining relations
$$
(-1+u_t)\mathrm{e}^{-1+u_t}=t=(-1-v_t)\mathrm{e}^{-1-v_t},
$$
we see that $u_t$ and $v_t$ satisfy $f(-1+u_t)=f(-1-v_t)$ with
$f(w)=we^{w}$. Consider the odd function
$$
\phi(w)=f(-1+w)-f(-1-w)=\tfrac{2}{\mathrm{e}}\bigl(w\cosh w-\sinh w\bigr).
$$
Its derivative $\phi'(w)=\frac{2}{\mathrm{e}}\,w\sinh w$ is positive for
$w>0$; hence $\phi(w)>0$ for $w>0$.  Taking $w=v_t$ we obtain
$f(-1+v_t)>f(-1-v_t)=t$.  If $u_t\geqslant v_t$, then, because $f$
is increasing on $[-1,+\infty)$, we would have $f(-1+u_t)\geqslant
f(-1+v_t)>t$, contradicting $f(-1+u_t)=t$.  Therefore $v_t>u_t$,
whence $s'(t)=\frac1{u_t}-\frac1{v_t}>0$ on $(-\tfrac1{\mathrm{e}},0)$, and
continuity yields the monotonicity on the closed interval.
\end{itemize}
This completes the proof.
\end{proof}
For example, take $(u,v)=(\frac12,2)$, the general formula gives $L_u=\frac{\mathrm{e}-1}{\sqrt{\mathrm{e}}}$ and $l_v=\frac{\mathrm{e}^2}{4}$, and thus
\begin{equation}\label{eq:Wcontinuity}
\tfrac{\mathrm{e}-1}{\sqrt{\mathrm{e}}}|x-y|^\frac12 \geqslant \big|\mathrm{e}^{W_0(x)}-\mathrm{e}^{W_0(y)}\big|\geqslant \big|\mathrm{e}^{W_{-1}(x)}-\mathrm{e}^{W_{-1}(y)}\big| \geqslant \tfrac{\mathrm{e}^2}{4}|x-y|^2.
\end{equation}
Now we used \eqref{eq:Wcontinuity} to prove the following inequality:
$$
|\eta(a)-\eta(b)|\leqslant \tfrac2{\mathrm{e}}|a-b|^\frac12,\quad (\forall a,b\in[0,1]).
$$
If $a$ or $b$ is $0$ or $1$, the inequality holds trivially.  Assume
$a,b\in(0,1)$.  We distinguish three cases, exploiting the symmetry
$\eta(a)=\eta(a')$ when $a' = \mathrm{e}^{W_{0}(a\log a)}\in(\mathrm{e}^{-1},1)$ for
$a\in(0,\mathrm{e}^{-1})$ (so that $a'$ is the ``twin" root of $x\log x = a\log
a$ in $(\mathrm{e}^{-1},1)$).

\medskip\noindent
\textbf{Case 1: $a,b\in [\mathrm{e}^{-1},1)$.} Set $x=\eta(a)$ and $y=\eta(b)$,
both lying in $[-\mathrm{e}^{-1},0)$.  By \eqref{eq:tworep}, $a=\mathrm{e}^{W_{0}(x)}$
and $b=\mathrm{e}^{W_{0}(y)}$.  Equation \eqref{eq:Wcontinuity} (with the roles of $x$ and $y$ interchanged)
gives
$$
\tfrac{\mathrm{e}^2}{4}\,(x-y)^{2}\leqslant|\mathrm{e}^{W_{0}(x)}-\mathrm{e}^{W_{0}(y)}| =
|a-b|.
$$
Hence $|a\log a-b\log b| = |x-y| \leqslant \frac2{\mathrm{e}} |a-b|^{\frac12}$.

\medskip\noindent
\textbf{Case 2: $a,b\in (0,\mathrm{e}^{-1}]$.} Now $x=\eta(a),y=\eta(b)$
again belong to $[-\mathrm{e}^{-1},0)$, but $a=\mathrm{e}^{W_{-1}(x)}$,
$b=\mathrm{e}^{W_{-1}(y)}$.  Equation \eqref{eq:Wcontinuity}  (now applied to $W_{-1}$) yields
$$
\tfrac{\mathrm{e}^2}{4}\,(x-y)^{2}\leqslant|\mathrm{e}^{W_{-1}(x)}-\mathrm{e}^{W_{-1}(y)}| =
|a-b|,
$$
and the conclusion follows identically.

\medskip\noindent
\textbf{Case 3: $a\in(0,\mathrm{e}^{-1})$, $b\in(\mathrm{e}^{-1},1)$ (or vice-versa).}
Let $a' = \mathrm{e}^{W_{0}(a\log a)}\in(\mathrm{e}^{-1},1)$ be the twin of $a$; then
$\eta(a) = \eta(a')$.  Applying \textbf{Case 1} to the pair $(a',b)$
gives
$$
|\eta(a)-\eta(b)| = | \eta(a')- \eta(b)| \leqslant  \tfrac2{\mathrm{e}} |a'-b|^{\frac12}.
$$
Because the mapping $a\mapsto a'$ is decreasing on $(0,\mathrm{e}^{-1})$ and
$a$ and $a'$ lie on opposite sides of $\mathrm{e}^{-1}$, we have $|a'-b|
\leqslant |a-b|$ (a simple geometric check).  Consequently,
$$
|\eta(a)-\eta(b)| \leqslant \tfrac2{\mathrm{e}} |a-b|^{\frac12}.
$$
The three cases exhaust all possibilities, completing the proof.

\subsection{From componentwise bounds to entropy bounds}%C4

For probability vectors $\boldsymbol{p},\boldsymbol{q}$ on $d$ points, put
$\delta_i=\min(|p_i-q_i|,1-|p_i-q_i|)$. The componentwise H\"{o}lder family gives
\begin{equation*}
|H(\boldsymbol{p})-H(\boldsymbol{q})| \leqslant\tfrac1{\mathrm{e}(1-\alpha)}\sum_i\delta_i^\alpha.
\end{equation*}
Concavity of $t^\alpha$ implies
\begin{equation*}
\sum_i\delta_i^\alpha  \leqslant d^{1-\alpha}\left(\sum_i\delta_i\right)^\alpha,
\end{equation*}
so
\begin{equation}\label{eq:holder-entropy-vector}
|H(\boldsymbol{p})-H(\boldsymbol{q})|  \leqslant\tfrac{d^{1-\alpha}}{\mathrm{e}(1-\alpha)} \|\boldsymbol{p}-\boldsymbol{q}\|_1^\alpha.
\end{equation}
Combining
\eqref{eq:holder-entropy-vector} with \eqref{eq:mirsky} gives the
analogous quantum estimate. It is explicit but has polynomial
dimension dependence, whereas Fannes-Audenaert has the optimal
logarithmic dependence. Therefore \eqref{eq:holder-entropy-vector}
is a convenience bound, not a sharpening of
\eqref{eq:fannes-audenaert}.

The two estimates serve different tasks. Fannes-Audenaert is
preferred when the total trace distance and dimension are the
natural parameters. The scalar Lambert inversion is preferred when
one isolated spectral contribution is constrained. A H\"{o}lder
envelope is preferred when a preceding estimate already has a
fractional-power form and a simple closed expression is more useful
than the optimal constant.

\subsection{An entropy-budget calculation}%C5

Suppose a proof produces one endpoint term $\eta(\delta)$ and
requires it to be at most $r$, with $0<r<\mathrm{e}^{-1}$. Equation
\eqref{eq:lambert-inversion} gives the exact admissible threshold
\begin{equation*}
\delta_{\max}(r)=\exp(W_{-1}(-r)).
\end{equation*}
For example, the leading approximation $\frac r{|\log r|}$ is already
informative when $r$ is very small, while one evaluation of $W_{-1}$
gives the exact endpoint root. If the full error is
$h_2(\delta)+\delta\log(d-1)$ rather than $\eta(\delta)$, the
Lambert expression no longer solves the complete inequality; it may
still provide an initial bracket for a monotone numerical solve.
This prevents an exact scalar inversion from being overstated as an
exact inverse of the dimension-dependent Fannes-Audenaert bound.

%===================================================================%
\section{Worked equality and nonequality examples}\label{app:examples}%D
%===================================================================%

\subsection{Product, pure, and Araki--Lieb states}%D1

If $\rho_{AB}=\rho_A\otimes\rho_B$, then
\begin{equation*}
S(AB)=S(A)+S(B),  \qquad I(A:B)=0.
\end{equation*}
This is the unique equality mechanism for subadditivity.

If $|\psi_{AB}\rangle$ is pure, then $S(AB)=0,S(A)=S(B)$, and the Araki--Lieb inequality is automatically saturated. A mixed
saturation example is obtained by taking $A=a_L\otimes a_R$ and
\begin{equation*}
\rho_{AB}=\rho_{a_L}\otimes|\Phi\rangle\langle\Phi|_{a_RB}.
\end{equation*}
Then
$$
S(A)=S(\rho_{a_L})+S(B),\quad  S(AB)=S(\rho_{a_L}),
$$
so $S(A)-S(B)=S(AB)$. This calculation makes visible which tensor
factor stores the uncorrelated mixedness and which purifies $B$.

\subsection{A classical Markov state}%D2

Let $B$ have distribution $p(b)$ and let $p(a| b)$ and $p(c|
b)$ be conditional distributions. Define
\begin{equation*}
p(a,b,c)=p(b)p(a| b)p(c| b).
\end{equation*}
For each $b$ of positive probability, the conditional distribution
of $(A,C)$ factorizes. Equation \eqref{eq:classical-cmi} therefore
gives $I(A:C| B)=0$. Embedded as a diagonal density operator,
this is a quantum Markov state whose decomposition has
one-dimensional left and right factors and whose block label is the
classical value of $B$.

The Petz recovery map is classical in this example. Given $b$, it
appends $c$ according to $p(c| b)$:
\begin{equation*}
\mathcal R(|b\rangle\langle b|)  =|b\rangle\langle b|\otimes\sum_cp(c| b)|c\rangle\langle c|.
\end{equation*}
Applying $\mathrm{id}_A\otimes\mathcal R$ to the $AB$ marginal reconstructs the
full distribution exactly.

\subsection{A genuinely quantum Markov state}%D3

Let $B=b_L\otimes b_R$, let $|\phi\rangle_{Ab_L}$ and $|\chi\rangle_{b_RC}$
be entangled pure states, and set
\begin{equation*}
\rho_{ABC} =|\phi\rangle\langle\phi|_{Ab_L}\otimes|\chi\rangle\langle\chi|_{b_RC}.
\end{equation*}
Although $A$ is entangled with part of $B$ and $C$ is entangled with
another part, there is no conditional correlation left between $A$
and $C$ once all of $B$ is known. Direct evaluation gives
\begin{align*}
  S(ABC)&=0,\\
  S(AB)&=S(b_RC)=S(C),\\
  S(BC)&=S(Ab_L)=S(A),\\
  S(B)&=S(b_L)+S(b_R)=S(A)+S(C),
\end{align*}
so $I(A:C| B)=0$. This example shows why quantum Markov structure
is not equivalent to diagonal classical conditioning.

\subsection{A separable outer marginal that is not Markov}%D4

Consider the three-qubit GHZ state
\begin{equation*}
|\mathrm{GHZ}\rangle_{ABC}  =\frac1{\sqrt2}(|000\rangle+|111\rangle).
\end{equation*}
The outer marginal is separable:
\begin{equation*}
\rho_{AC}=\frac12|00\rangle\langle00|+\frac12|11\rangle\langle11|.
\end{equation*}
Nevertheless,
\begin{equation*}
S(AB)=S(BC)=S(B)=\log2,  \qquad S(ABC)=0,
\end{equation*}
and therefore $I(A:C| B)=\log2>0$.
Thus separability of $\rho_{AC}$ is necessary for exact Markov
structure but far from sufficient.

\subsection{Pairwise independence without conditional independence}%D5

Let $A$ and $C$ be independent uniform bits and set $B=A\oplus C$.
Every pair among $A,B,C$ is independent, so all pairwise mutual
informations vanish. Given $B$, however, the value of $A$ determines
$C$. Consequently, $I(A:C| B)=\log2$. This classical example demonstrates why selected two-body
observables or pairwise entropies do not determine conditional
independence. The same distribution, viewed as a diagonal quantum
state, gives the identical lesson for quantum conditional mutual
information.

\subsection{A support-sensitive perturbation}%D6

Begin with a full-support classical Markov distribution $p_0(a,b,c)$
and perturb it smoothly to $\boldsymbol{p}_\varepsilon=\boldsymbol{p}_0+\varepsilon \boldsymbol{q}$ with
$\sum_j q_j=0$. Because conditional mutual information is minimized at
$\boldsymbol{p}_0$ within the affine space of normalized distributions, its first
variation vanishes and $I(A:C| B)_{\boldsymbol{p}_\varepsilon}=O(\varepsilon^2)$ under a fixed positive lower bound on $\boldsymbol{p}_0$.

If the perturbation creates probability on an event outside the
support of $\boldsymbol{p}_0$, logarithmic endpoint terms appear and the scaling
may become $\varepsilon\log\frac1\varepsilon$. The contrast explains
why quantitative stability bounds that are uniform over all states
are weaker than local bounds around a faithful reference state.

\subsection{Commuting and noncommuting Holevo ensembles}%D7

For commuting states $\rho_x=\sum_jq(j| x)| j\rangle\langle j|$,
measurement in the basis $\{| j\rangle\}$ converts the ensemble to its
full classical description without losing relative entropy. Hence
accessible information reaches $\chi$.

For two nonorthogonal pure states with positive priors, the density
operators do not commute. No measurement can attain the Holevo
quantity exactly, because equality would broadcast both pure states.
The gap can be small when the states are nearly orthogonal, but
exact equality remains rigid. This is a useful example of
approximate numerical saturation without exact algebraic saturation.

\subsection{Correctable and noncorrectable channels}%D8

For the identity channel, the environment is one dimensional,
$I(R:E)=0$, and coherent information equals $S(\rho)$ for every
input. For a channel that discards the input and prepares a fixed
state, the environment can retain a complete purification of the
input; unless $\rho$ is pure on a one-dimensional support, coherent
information is strictly smaller than $S(\rho)$ and no recovery map
exists.

On a code, condition \eqref{eq:knill-laflamme} interpolates between
these extremes. It states that the environment's matrix of error
overlaps is independent of the encoded vector. The environment can
learn which error occurred but not which logical state was sent.
That is exactly the decoupling content of coherent-information
saturation.

%=====================================================================================%
\section{Proof architecture for monotonicity and strong subadditivity}\label{app:proof-architecture}%E
%=====================================================================================%

\subsection{Operator convexity behind joint convexity}%E1

The twirling proof of data processing in Section~\ref{sec:basic}
uses joint convexity as its only nontrivial operator input. It is
therefore useful to record where joint convexity comes from. For
commuting positive numbers, the function
\begin{equation*}
(x,y)\longmapsto x\log\tfrac{x}{y}
\end{equation*}
is the perspective of the convex function $t\mapsto t\log t$. In the
matrix setting, left and right multiplication replace the scalar
ratio. Define commuting positive superoperators
\begin{equation*}
\mathbb L_{\boldsymbol{A}}(\boldsymbol{X})=\boldsymbol{AX},
\qquad   \mathbb R_{\boldsymbol{B}}(\boldsymbol{X})=\boldsymbol{XB}.
\end{equation*}
For positive definite $\boldsymbol{A},\boldsymbol{B}$, the relative modular operator is
\begin{equation*}
\Delta_{\boldsymbol{A},\boldsymbol{B}}= \mathbb L_{\boldsymbol{A}}  \mathbb R_{\boldsymbol{B}^{-1}}.
\end{equation*}
The two superoperators commute even when $\boldsymbol{A}$ and $\boldsymbol{B}$ do not. Quantum
relative entropy can be written as
\begin{equation*}
D(\boldsymbol{A}|| \boldsymbol{B})=\left\langle \boldsymbol{B}^{\frac12},    \Delta_{\boldsymbol{A},\boldsymbol{B}}\log\Delta_{\boldsymbol{A},\boldsymbol{B}}(\boldsymbol{B}^{\frac12})   \right\rangle_{\mathrm{HS}},
\end{equation*}
where $\langle \boldsymbol{X},\boldsymbol{Y}\rangle_{\mathrm{HS}}=\mathrm{Tr} [\boldsymbol{X}^\dagger \boldsymbol{Y}]$.

The operator perspective theorem says that the perspective
associated with an operator-convex function is jointly convex.
Applying it to $t\log t$ gives \eqref{eq:joint-convexity}. Effros's
matrix-convexity proof makes this route particularly transparent
\cite{Effros2009}. Lieb's original approach instead starts from
concavity of
\begin{equation*}
(\boldsymbol{A},\boldsymbol{B})\longmapsto\mathrm{Tr}\Big[\boldsymbol{K}^\dagger \boldsymbol{A}^p\boldsymbol{KB}^{1-p}\Big],
\qquad 0\leqslant p\leqslant1,
\end{equation*}
and obtains relative entropy by differentiation at an endpoint
\cite{Lieb1973}. The two approaches package the same noncommutative
convexity in different languages.

The singular case follows by replacing $\boldsymbol{A},\boldsymbol{B}$ with $\boldsymbol{A}+\varepsilon
\mathbb I,\boldsymbol{B}+\varepsilon \mathbb I$, applying the faithful result, and taking
$\varepsilon\downarrow0$. Lower semicontinuity preserves the
inequality and automatically enforces the support convention.

\subsection{Twirling as a conditional expectation}%E2

Choose an orthonormal basis $\{| j\rangle\}_{j=0}^{d-1}$ for the subsystem B, let
$\omega=\exp(\mathrm{i}\frac{2\pi}{d})$, and define the Weyl unitaries
\begin{equation*}
\boldsymbol{X}| j\rangle=|j+1\bmod d\rangle,  \qquad   \boldsymbol{Z}| j\rangle=\omega^j| j\rangle,  \qquad
\boldsymbol{U}_{pq}=\boldsymbol{X}^p\boldsymbol{Z}^q.
\end{equation*}
They satisfy the averaging identity
\begin{equation}\label{eq:weyl-twirl-single}
\frac1{d^2}\sum_{p,q=0}^{d-1}  \boldsymbol{U}_{pq}\boldsymbol{YU}_{pq}^\dagger  =\tfrac{\mathrm{Tr}[\boldsymbol{Y}]}{d}\mathbb I_B.
\end{equation}
Expanding an operator on the composite system $AB$ in matrix units on the subsystem $A$ and applying
\eqref{eq:weyl-twirl-single} to each coefficient gives
\eqref{eq:twirling}. Thus the map
\begin{equation*}
\mathbb E_B(\boldsymbol{X}_{AB})  =\mathrm{Tr}_B[\boldsymbol{X}_{AB}]\otimes\tfrac{\mathbb I_B}{d_B}
\end{equation*}
is a convex combination of unitary conjugations. It is a
trace-preserving conditional expectation onto the subalgebra
$\mathcal L(\mathcal H_A)\otimes I_B$.

Joint convexity gives
\begin{eqnarray*}
  &&D(\mathbb E_B(\rho)||\mathbb E_B(\sigma))\\
  &&\leqslant\frac1{d_B^2}\sum_{p,q}
  D\left(  (\mathbb I\otimes \boldsymbol{U}_{pq})\rho(\mathbb I\otimes \boldsymbol{U}_{pq}^\dagger)   ||    (\mathbb I\otimes \boldsymbol{U}_{pq})\sigma(\mathbb I\otimes \boldsymbol{U}_{pq})^\dagger)  \right)\\
  &&=D(\rho||\sigma).
\end{eqnarray*}
Since tensoring both arguments with $\frac{\mathbb I_B}{d_B}$ does not change
relative entropy, the left side equals $D(\rho_A||\sigma_A)$.
This proves partial-trace monotonicity without assuming the general
data-processing theorem.

\subsection{Isometries, environments, and general channels}%E3

If $\boldsymbol{V}^\dagger \boldsymbol{V}=\mathbb I$, the nonzero spectra of $\rho$ and $\boldsymbol{V}\rho \boldsymbol{V}^\dagger$ agree,
and functional calculus on the range of $\boldsymbol{V}$ gives
\begin{equation*}
\log(\boldsymbol{V}\rho \boldsymbol{V}^\dagger)=\boldsymbol{V}(\log\rho)\boldsymbol{V}^\dagger
\end{equation*}
on that range. Therefore
\begin{equation}\label{eq:isometric-invariance}
D(\boldsymbol{V}\rho \boldsymbol{V}^\dagger|| \boldsymbol{V}\sigma \boldsymbol{V}^\dagger)=D(\rho||\sigma).
\end{equation}
Every channel is an isometry followed by a partial trace, so
\eqref{eq:isometric-invariance} and the preceding subsection prove
data processing.

This factorization also identifies where information is lost. The
isometry is reversible on its range and cannot decrease relative
entropy. Any loss occurs when the environment is discarded. Equality
in data processing is therefore an assertion that the environment
contains no irretrievable information about the statistical
distinction between $\rho$ and $\sigma$.

\subsection{Why the Petz theorem is stronger than tightness in one estimate}%E4

The twirling proof expresses a partial trace as an average of
unitary conjugations. Equality in the final convexity inequality is
necessary for equality under partial trace, but analyzing equality
separately for every unitary in that average obscures the invariant
structure. Petz's theorem packages all equality constraints into one
recovery map and one reference state.

The reference state is indispensable. A channel may be reversible on
one state for trivial reasons: a constant channel can reproduce a
single prescribed output. Sufficiency asks for simultaneous recovery
of $\rho$ and $\sigma$, or equivalently preservation of the
log-likelihood information represented by the pair. In statistical
language, the output algebra is sufficient for the experiment
$\{\rho,\sigma\}$.

In the strong-subadditivity reduction, the reference is not an
arbitrary product state. It is $\rho_A\otimes\rho_{BC}$, which
shares the $A$ and $BC$ marginals of the state under study. That
choice is what turns the abstract Petz map into
$\mathrm{id}_A\otimes\mathcal R_{B\to BC}$ and ensures that only the middle system
is used to reconstruct $C$.

\subsection{Pinsker bounds and what they do not prove}%E5

Quantum Pinsker's inequality, with natural logarithms, states
\begin{equation*}
D(\rho||\sigma) \geqslant\tfrac12\|\rho-\sigma\|_1^2.
\end{equation*}
See, for example, \cite{OhyaPetz2004} for this normalization.
Applied to \eqref{eq:mutual-relative}, it gives
\begin{equation}\label{eq:mutual-pinsker}
I(A:B)_\rho  \geqslant\tfrac12\|\rho_{AB}-\rho_A\otimes\rho_B\|_1^2.
 \end{equation}
Thus small mutual information directly implies trace-norm proximity
to the unique product state with the same marginals.

There is no analogous substitution of $I(A:C| B)$ into Pinsker
that yields distance to an exact Markov state, because conditional
mutual information is a relative-entropy \emph{loss}, not generally
the relative entropy to a normalized Markov state. The exponential
operator $\Omega_{ABC}$ in \eqref{eq:omega-repeat} can be
subnormalized, while a recovered state from Fawzi-Renner need not
be Markov. Confusing these objects is one source of incorrect
stability claims.

\subsection{Concavity consequences}%E6

Data processing also proves the Holevo bound in one line. For the cq
state $\omega_{XB}$ and measurement channel $\mathcal M$, one has
\begin{equation*}
I(X:B)_\omega  =D(\omega_{XB}||\omega_X\otimes\omega_B)  \geqslant  D(\omega_{XY}||\omega_X\otimes\omega_Y)  =I(X:Y).
\end{equation*}
Similarly, applying data processing to one subsystem of a bipartite
state gives monotonicity of mutual information under local channels.

Conditional entropy concavity follows by adjoining a classical
mixture register. Let
\begin{equation*}
\Omega_{XAB}=\sum_xp_x| x\rangle\langle x|_X\otimes\rho_{AB}^{(x)}.
\end{equation*}
Strong subadditivity in the form $I(X:A| B)_\Omega\geqslant0$ expands
to
\begin{equation*}
S(A| B)_{\sum_xp_x\rho^{(x)}}  \geqslant\sum_xp_xS(A| B)_{\rho^{(x)}},
\end{equation*}
which is \eqref{eq:conditional-concavity}. Equality means that
$X-A-B$ has the corresponding Markov structure after the systems are
ordered to match the conditional mutual information.

%=====================================================================%
\section{Operational equality theorems in detail}\label{app:operational-details}%F
%=====================================================================%

\subsection{A proof of the Holevo equality criterion}%F1

Assume a measurement $\mathcal M_{B\to Y}$ attains $I(X:Y)=I(X:B)$ for the
state \eqref{eq:cq-state}. Petz's theorem supplies a channel
$\mathcal P_{Y\to B}$ such that
\begin{equation*}
(\mathrm{id}_X\otimes\mathcal P\circ\mathcal M)(\omega_{XB})=\omega_{XB}.
\end{equation*}
Comparing the diagonal $X$ blocks and using $p_x>0$ gives
\begin{equation}\label{eq:eb-fixes-ensemble}
(\mathcal P\circ\mathcal M)(\rho_x)=\rho_x  \qquad\text{for every }x.
\end{equation}
Because $Y$ is classical, write
\begin{equation*}
\mathcal M(\tau)=\sum_y\mathrm{Tr}[\boldsymbol{M}_y\tau]| y\rangle\langle y|,  \qquad  \mathcal P(| y\rangle\langle y|)=\tau_y.
\end{equation*}
Then $\mathcal P\circ\mathcal M$ is measure-and-prepare. Define
\begin{equation*}
\mathcal B(\tau)  =\sum_y\mathrm{Tr}[\boldsymbol{M}_y\tau]\tau_y\otimes\tau_y.
\end{equation*}
Both marginals of $\mathcal B(\rho_x)$ equal $\rho_x$ by
\eqref{eq:eb-fixes-ensemble}; hence $\mathcal B$ broadcasts the ensemble.
The no-broadcasting theorem implies pairwise commutativity
\cite{BarnumCavesFuchsJozsaSchumacher1996}.

Conversely, if all $\rho_x$ commute, choose a common eigenbasis and
measure it. The resulting classical channel retains every likelihood
ratio among the ensemble states, so the cq relative entropy and
hence mutual information are unchanged. This completes the proof of
\eqref{eq:holevo-equality}.

The argument separates three notions that are sometimes conflated:
\begin{enumerate}[(i)]
\item $I_{\mathrm{acc}}=\chi$ requires commutativity;
\item zero-error discrimination requires orthogonal supports;
\item equality for one fixed binary decision problem may hold under weaker conditions than equality for the full ensemble information.
\end{enumerate}

\subsection{Equivalent conditions for exact quantum error correction}%F2

Let $\mathcal C\subseteq\mathcal H_A$ be a code subspace with projector $\boldsymbol{P}$, and
let $\pi=\frac{\boldsymbol{P}}{\mathrm{Tr}[\boldsymbol{P}]}$ be the maximally mixed code state. Choose a
purification $|\Phi\rangle_{R\mathcal C}$ of $\pi$ and a Stinespring isometry
$\boldsymbol{U}:A\to BE$ for the noise channel $\mathcal N$. The following conditions
are equivalent:
\begin{enumerate}[(i)]
\item There exists a recovery channel $\mathcal R$ such that $(\mathcal R\circ\mathcal N)(\rho)=\rho$ for every state supported on $\mathcal C$.
\item The Knill--Laflamme relations \eqref{eq:knill-laflamme} hold.
\item The environment output is independent of the encoded state.
\item The reference and environment are decoupled for the maximally entangled code input:
\begin{equation*}
\rho_{RE}=\pi_R\otimes\rho_E.
\end{equation*}
\item Coherent information saturates:
\begin{equation*}
I_c(\pi,\mathcal N)=S(\pi)=\log(\dim\mathcal C).
\end{equation*}
\end{enumerate}

To see (ii)$\Leftrightarrow$(iii), expand the complementary channel
in a Kraus basis:
\begin{equation*}
\mathcal N^c(\rho) =\sum_{a,b}\mathrm{Tr}(\boldsymbol{E}_b^\dagger \boldsymbol{E}_a\rho)| a\rangle\langle b|.
\end{equation*}
The output is constant over code states precisely when the
compression $\boldsymbol{PE}_b^\dagger \boldsymbol{E}_a\boldsymbol{P}$ is scalar on the code. Conditions (iii) and
(iv) are the same statement tested on a purification. Equation
\eqref{eq:coherent-decoupling} gives (iv)$\Leftrightarrow$(v).
Finally, decoupling implies that all information about the reference
is present in $B$, from which the standard purification-isometry
argument constructs a recovery channel. This is the entropic proof
of the Knill--Laflamme theorem developed in
\cite{SchumacherNielsen1996,KnillLaflamme1997}.

For a single non-full-rank input state, coherent-information
equality guarantees reversibility on its support, not necessarily on
a larger proposed code. The support qualification is essential:
directions never populated by the reference state cannot be
certified by an entropic equality evaluated only on that state.

\subsection{Exact Markov extensions and separability}%F3

Suppose an extension $\rho_{ABE}$ satisfies $I(A:B| E)=0$. The
Markov decomposition of $E$ is
\begin{equation*}
\mathcal H_E=\bigoplus_j\mathcal H_{e_j^L}\otimes\mathcal H_{e_j^R},  \qquad  \rho_{ABE}=\bigoplus_jp_j\rho_{Ae_j^L}^{(j)}\otimes\rho_{e_j^RB}^{(j)}.
\end{equation*}
Tracing out $E$ gives
\begin{equation*}
\rho_{AB}=\sum_jp_j\rho_A^{(j)}\otimes\rho_B^{(j)},
\end{equation*}
which is separable. Conversely, every separable state
\begin{equation*}
\rho_{AB}=\sum_jp_j\rho_A^{(j)}\otimes\rho_B^{(j)}
\end{equation*}
has a classical extension
\begin{equation*}
\rho_{ABE}  =\sum_jp_j\rho_A^{(j)}\otimes\rho_B^{(j)}\otimes| j\rangle\langle j|_e
\end{equation*}
with zero conditional mutual information. Thus a state is separable
if and only if it admits an exact Markov extension through some
finite classical system.

This exact equivalence does not alone prove faithfulness of squashed
entanglement. The definition takes an infimum over extensions whose
dimensions are not a priori bounded. A sequence of non-Markov
extensions can have conditional mutual information tending to zero
without containing an exact zero member. The faithfulness theorems
control this limiting process quantitatively
\cite{BrandaoChristandlYard2011,LiWinter2014}.

\subsection{Equality for Gibbs-preserving dynamics}%F4

Let $\Phi$ satisfy $\Phi(\gamma_\beta)=\gamma_\beta$. Equation
\eqref{eq:free-energy-relative-entropy} and data processing give
\begin{equation*}
F_\beta(\rho)-F_\beta(\gamma_\beta)  \geqslant  F_\beta(\Phi(\rho))-F_\beta(\gamma_\beta).
\end{equation*}
Equality is equivalent to
\begin{equation*}
D(\rho||\gamma_\beta)=D(\Phi(\rho)||\gamma_\beta),
\end{equation*}
because the reference state is fixed. Petz's theorem then gives the
recovery map
\begin{equation*}
\mathcal R_{\gamma_\beta,\Phi}^{\mathrm P}(\boldsymbol{X}) =\gamma_\beta^{\frac12}\Phi^*\left( \gamma_\beta^{-\frac12}\boldsymbol{X}\gamma_\beta^{-\frac12} \right)  \gamma_\beta^{\frac12},
\end{equation*}
where the middle occurrences of $\gamma_\beta$ refer to
$\Phi(\gamma_\beta)=\gamma_\beta$ on the output space. If the input
and output Hamiltonians differ, their two Gibbs states must be
written separately. The equality criterion concerns recoverability
of the pair, not whether the channel has a thermodynamic inverse on
every input.

\subsection{Overlapping Markov conditions}%F5

Suppose four systems satisfy
$$
I(A:C| B)=0,  \qquad  I(A:D| BC)=0.
$$
The chain rule gives $I(A:CD| B)=0$. There is consequently a
recovery channel from $B$ to $BCD$ for the state. One can also
recover $C$ from $B$ and then $D$ from $BC$ sequentially. These
statements agree at the level of the target state, but arbitrary
choices of exact recovery channels need not compose identically
outside the support of the relevant marginals.

The direct-sum decompositions have the same subtlety. The first
equality decomposes $B$ into blocks adapted to correlations between
$A$ and $C$. The second decomposes $BC$ relative to $A$ and $D$. A
common refinement may exist on the state support, but it is not
obtained by simply tensoring independently selected factorization
labels. Classifying such compatible families is an
operator-algebraic problem about commuting conditional expectations
and their centers.

%=======================================================================%
\section{Practical saturation tests and further consequences}\label{app:tests}%G
%=======================================================================%

\subsection{A hierarchy of equality tests}%G1

In finite dimensions, the equality conditions can be checked at
several levels. The cheapest test is entropic: compute the defect
and decide whether it is zero within exact arithmetic or a justified
numerical tolerance. An entropic test is necessary but does not by
itself display the structure. The next level is operator algebra:
compare the state with the product, factorized, exponential, or
recovered operator predicted by the theorem. The final level is
structural: construct the tensor factors or direct-sum blocks that
explain why equality holds.

For subadditivity, these levels collapse to a simple sequence:
\begin{enumerate}[(i)]
\item compute $I(A:B)$;
\item compute $\rho_A\otimes\rho_B$;
\item verify $\rho_{AB}=\rho_A\otimes\rho_B$.
\end{enumerate}
There is no hidden decomposition. If floating-point data are used,
Pinsker's inequality \eqref{eq:mutual-pinsker} converts the entropy
defect into a certified trace-distance bound.

For Araki-Lieb, first choose the orientation. If $S(A)\geqslant S(B)$,
define
\begin{equation*}
\delta_{\mathrm{AL}}  :=S(AB)+S(B)-S(A)\geqslant0.
\end{equation*}
Exact equality is equivalent to product structure of $\rho_{BC}$ in
any purification. Numerically, one may purify $\rho_{AB}$ from its
spectral decomposition, form $\rho_{BC}$, and test $\rho_{BC}=\rho_B\otimes\rho_C$.
If equality holds, a Schmidt decomposition of the purification
across $B:(AC)$ and $C:(AB)$ can be combined to identify the support
isometry $A\cong a_L\otimes a_R$. The factorization is a statement
about the support of $\rho_A$; demanding a tensor factorization of
unused zero-eigenspaces can create an artificial obstruction.

For strong subadditivity, the natural hierarchy is
\begin{equation*}
\begin{aligned}
I(A:C\mid B)=0
 &\Longleftrightarrow
 (\mathrm{id}_A\otimes\mathcal R^{\mathrm P})(\rho_{AB})=\rho_{ABC}\\
 &\Longleftrightarrow
\rho_{ABC}\text{ has the form \eqref{eq:markov-state-decomposition}}.
\end{aligned}
\end{equation*}
The Petz test is usually easier than explicitly finding the
direct-sum factors. It requires only marginalization, support
inverses, and matrix multiplication. The structural decomposition is
more informative but may require diagonalizing the center of a
fixed-point algebra.

\subsection{Support-aware computation of the Petz map}%G2

Suppose matrices are given numerically. Diagonalize
\begin{equation*}
\rho_B=\sum_jb_j| j\rangle\langle j|,  \qquad b_j\geqslant0,
\end{equation*}
and define the Moore--Penrose support inverse
\begin{equation*}
\rho_B^{-\frac12}  =\sum_{j:b_j>0}b_j^{-\frac12}| j\rangle\langle j|.
\end{equation*}
In exact mathematics, the condition $b_j>0$ is unambiguous. In
floating-point work, the cutoff must be chosen relative to a
perturbation model; otherwise a tiny physical eigenvalue can be
mistaken for zero, or numerical noise can be inverted into a huge
spurious component.

After constructing \eqref{eq:petz-ssa}, verify three properties
separately:
\begin{align*}
\mathcal R^{\mathrm P}(\rho_B)&=\rho_{BC},\\
(\mathrm{id}_A\otimes\mathcal R^{\mathrm P})(\rho_{AB})&=\rho_{ABC},\\
\mathrm{Tr}\Big[\mathcal R^{\mathrm P}(\boldsymbol{X})\Big]&=\mathrm{Tr}[\boldsymbol{X}]
\quad\text{for }\boldsymbol{X}\text{ supported on }\mathrm{supp}[\rho_B].  
\end{align*}
The first and third are consistency checks on the implementation;
the second is the equality test. Extending the map outside
$\mathrm{supp}[\rho_B]$ is irrelevant to these equations but necessary if the
output is to be represented as a channel on the full matrix algebra.

For a small but nonzero defect, compare the ordinary Petz output, a
rotated Petz output, and a numerically optimized recovery channel if
available. Fawzi-Renner guarantees that some recovery map performs
well, not that the unrotated Petz map is optimal for every state. A
poor ordinary-Petz fidelity therefore does not contradict small
conditional mutual information.

\subsection{Recoverability versus proximity to the Markov set}%G3

Let $I(A:C| B)_\rho=\varepsilon$. The recovery theorem gives a state
\begin{equation*}
\widetilde\rho_{ABC}  =(\mathrm{id}_A\otimes\mathcal R)(\rho_{AB})
\end{equation*}
with $\|\rho-\widetilde\rho\|_1\leqslant2\sqrt\varepsilon$. It is
tempting to conclude that $\widetilde\rho$ is Markov because it was
produced by a recovery channel. That conclusion is incorrect. An
arbitrary channel acting on $B$ may use correlations already present
in $AB$ to produce a state with nonzero $I(A:C| B)$. Exact Markov
recovery requires the same channel to satisfy the reference-marginal
relation in \eqref{eq:ssa-some-recovery} in the equality setting.

The distance to the Markov set is
\begin{equation*}
d_{\mathrm{Markov}}(\rho)  :=\inf_{\sigma:I(A:C| B)_\sigma=0}   \|\rho-\sigma\|_1.
\end{equation*}
There is no dimension-independent implication
$d_{\mathrm{Markov}}(\rho)\leqslant f(\varepsilon)$ with
$f(\varepsilon)\to0$ for unrestricted finite-dimensional states.
Useful positive statements require additional hypotheses, such as a
classical conditioning register, bounded local dimensions, commuting
marginals, a spectral lower bound, or a locality/Gibbs assumption.
Any stability theorem should name both the norm and the assumptions.

In the fully classical case, the situation is simpler. If $p(a,b,c)$
is a distribution, define its Markovization
\begin{equation*}
q(a,b,c)=p(b)p(a| b)p(c| b).
\end{equation*}
Then
\begin{equation*}
D(\boldsymbol{p}|| \boldsymbol{q})=I(A:C| B)_{\boldsymbol{p}}.
\end{equation*}
Pinsker therefore gives direct total-variation proximity to an exact
Markov distribution. The failure of an identical argument in the
quantum case is a genuinely noncommutative phenomenon: there is no
universal normalized state obtained by multiplying the three
marginals in the classical order.

\subsection{Equality under local processing}%G4

Let $\Phi_A$ and $\Psi_B$ be local channels. Mutual information
obeys
\begin{equation*}
I(A:B)_\rho  \geqslant I(A':B')_{(\Phi\otimes\Psi)(\rho)}.
\end{equation*}
Equality is equivalent to preservation of the relative entropy
between $\rho_{AB}$ and $\rho_A\otimes\rho_B$. Petz's theorem
supplies a recovery channel for this pair. If both local channels
are treated separately, one obtains local Petz maps with respect to
the two marginals. Equality therefore means that all correlations
measured by mutual information survive the local processing, even
though individual observables may be represented differently.

For a measurement on $B$, this criterion becomes the Holevo equality
analysis when $A$ is classical. For a partial trace on part of $B$,
it becomes a Markov condition. For a noisy encoding channel, it
becomes an error-correction condition. These are not analogies
imposed after the fact; they are specializations of the same
relative-entropy equality theorem.

Conditional mutual information also decreases under local channels
on the outer systems:
\begin{equation*}
I(A:C| B)_\rho  \geqslant I(A':C'| B)_{(\Phi_A\otimes\mathrm{id}_B\otimes\Psi_C)(\rho)}.
\end{equation*}
This follows by writing conditional mutual information as a
difference of relative entropies or by applying data processing to a
recovery formulation. Equality again expresses sufficiency of the
outer channels for the statistical pair used in the SSA reduction.

\subsection{Equality faces of entropy cones}%G5

For $n$ parties, collect the nonempty subsystem entropies into a
vector
\begin{equation*}
h(\rho)=\bigl(S(X)_\rho\bigr)_{\varnothing\neq X\subseteq[n]}.
\end{equation*}
Universal linear entropy inequalities define half-spaces containing
all such vectors. Saturating an inequality places $h(\rho)$ on a
face of the corresponding outer cone. Subadditivity faces are
characterized by product marginals, and SSA faces by Markov
decompositions on the associated triple.

The entropy vector alone does not determine the state decomposition.
Distinct states can share all subsystem entropies, and a point on
the intersection of several faces may admit inequivalent algebraic
realizations. Nevertheless, equality theorems attach structural
information to each face and constrain how intersections can be
realized. For example, simultaneous vanishing of a chain of
conditional mutual informations yields sequential recovery and a
compatible family of conditional expectations.

Classical entropy vectors obey non-Shannon inequalities beyond the
elementary Shannon cone
\cite{MakarychevMakarychevRomashchenkoVereshchagin2002}. Holographic
states obey further inequalities such as monogamy of mutual
information, leading to a smaller holographic cone
\cite{BaoNezamiOoguriStoicaSullyWalter2015}. These inequalities
require their respective hypotheses. A saturation analysis that
mixes classical, general quantum, and holographic cones without
stating the state class can produce formally attractive but invalid
conclusions.

\subsection{Classical conditioning registers}%G6

When the conditioning system is classical, conditional mutual
information decomposes into an average and the equality condition
becomes blockwise. Let
\begin{equation*}
\rho_{AXC}  =\sum_xp_x\rho_{AC}^{(x)}\otimes| x\rangle\langle x|_X.
\end{equation*}
Using the block-entropy formula in each term of $I(A:C| X)$ gives
\begin{equation}\label{eq:cmi-classical-register}
I(A:C| X)_\rho  =\sum_xp_x I(A:C)_{\rho^{(x)}}.
\end{equation}
Every summand is nonnegative, so
\begin{equation}\label{eq:cq-markov-blocks}
I(A:C| X)_\rho=0
\iff  \rho_{AC}^{(x)}=\rho_A^{(x)}\otimes\rho_C^{(x)}  \quad\text{for all }x\text{ with }p_x>0.
\end{equation}
This is the exact quantum analogue of conditional independence when
the conditioning information can be read without disturbance.

Equation \eqref{eq:cmi-classical-register} is also a useful
diagnostic for proposed examples. If a state is already block
diagonal in a declared classical register, there is no need to
construct the full Petz map: one may test mutual information in each
block. Conversely, measuring a genuinely quantum conditioning system
generally changes the conditional mutual information and may destroy
or create apparent classical conditional independence. A measurement
outcome is not a substitute for the full algebra carried by $B$.

For a separable state
$\rho_{AC}=\sum_xp_x\rho_A^{(x)}\otimes\rho_C^{(x)}$, adjoining the
label $X$ gives an exact Markov extension by
\eqref{eq:cq-markov-blocks}. Different separable decompositions give
different Markov extensions, which need not be related by an
isometry on $X$. Thus the existence of a Markov extension is
intrinsic to separability, while the particular conditioning
register and its classical resolution are not unique.

The formula also clarifies why forgetting classical side information
can increase correlation. Tracing out $X$ produces
\begin{equation*}
\rho_{AC}=\sum_xp_x\rho_A^{(x)}\otimes\rho_C^{(x)},
\end{equation*}
which can have positive mutual information even though $I(A:C|
X)=0$. Conditional independence does not say that the outer systems
are uncorrelated; it says that their correlation is completely
mediated by the conditioning system.

\subsection{A recommended verification order}%G7

For an exact claim in finite dimensions, the following order
minimizes hidden assumptions:
\begin{enumerate}[(1)]
\item Fix the logarithm base and fidelity convention.
\item Record the support projections of every state and marginal.
\item Compute the entropy defect from spectra as an initial check.
\item Reexpress the defect as a relative entropy or relative-entropy loss.
\item Apply the relevant equality theorem: Klein, purification plus product structure, or Petz sufficiency.
\item Verify the proposed factorization or recovery equation directly.
\item Only then infer an operational conclusion such as independence, perfect correction, or reversibility.
\end{enumerate}

For an approximate claim, two additional steps are necessary:
specify the metric or fidelity, and track every dependence on
dimension and minimum eigenvalues. A statement that an entropy
defect is ``small'' is incomplete until the comparison scale and the
desired structural conclusion are named.

%=====================================================%
\section{Notation and bibliographic notes}\label{app:notes}%H
%=====================================================%

\subsection{Notation table}%H1

\begin{table}[ht]
\centering
\begin{tabular}{ll} \hline
Symbol & Meaning \\
 \hline
$S(A)_\rho$ & $-\mathrm{Tr}[\rho_A\log\rho_A]$ \\
$D(\rho||\sigma)$ & Umegaki quantum relative entropy \\
$I(A:B)$ & $S(A)+S(B)-S(AB)$ \\
$I(A:C| B)$ & $S(AB)+S(BC)-S(B)-S(ABC)$ \\
$S(A| B)$ & $S(AB)-S(B)$ \\
$T(\rho,\sigma)$ & $\tfrac12\|\rho-\sigma\|_1$ \\
$F(\rho,\sigma)$ & $\|\sqrt\rho\sqrt\sigma\|_1$ \\
$\Phi^*$ & Hilbert--Schmidt adjoint of $\Phi$ \\
$\mathcal R^{\mathrm P}_{\sigma,\Phi}$ & Petz recovery map \\
$\mathrm{supp}[\rho]$ & Orthogonal complement of $\ker\rho$ \\ \hline
\end{tabular}
\caption{Notation used throughout the paper.} \label{tab:notation}
\end{table}
Tensor identities on missing subsystems are usually suppressed. For
example, $\log\rho_{AB}$ inside an expression on $ABC$ means
$\log\rho_{AB}\otimes \mathbb I_C$. All inverse powers are support inverses.
Fidelity is the unsquared root fidelity; this convention accounts
for the factor $2$ in \eqref{eq:fawzi-renner}.

\subsection{Foundational sources}%H2

The two 1973 Lieb--Ruskai papers play different bibliographic roles.
The \emph{Physical Review Letters} article \cite{LiebRuskai1973PRL}
announces the fundamental property, while the \emph{Journal of
Mathematical Physics} paper \cite{LiebRuskai1973JMP} gives the proof
of strong subadditivity. Lieb's companion concavity theorem
\cite{Lieb1973} supplies the central trace-function input. Araki and
Lieb's earlier paper \cite{ArakiLieb1970} is the source for the
entropy triangle inequality.

For data processing, Lindblad \cite{Lindblad1975} and Uhlmann
\cite{Uhlmann1977} are the foundational channel and interpolation
references. Petz's papers \cite{Petz1986,Petz1988,Petz2003} should
be cited at equality and recovery statements, not merely in a
general historical paragraph. The finite-dimensional Markov
decomposition belongs to Hayden, Jozsa, Petz, and Winter
\cite{HaydenJozsaPetzWinter2004}; Koashi--Imoto
\cite{KoashiImoto2002} supplies a closely related invariant-state
decomposition but is not a substitute attribution for the SSA
equality theorem.

\subsection{Continuity and recovery sources}%H3

Fannes's original estimate \cite{Fannes1973} established uniform
continuity in finite dimension. Audenaert \cite{Audenaert2007}
determined the sharp trace-distance modulus used in
\eqref{eq:fannes-audenaert}. The Lambert references
\cite{CorlessGonnetHareJeffreyKnuth1996,Mezo2022} support branch
definitions, derivatives, and asymptotics; the scalar entropy
estimates in this paper are proved directly and should not be
attributed to those references.

Fawzi and Renner \cite{FawziRenner2015} proved existence of a
high-fidelity recovery map from small conditional mutual
information. The later universal-map formulation and rotated
recovery construction are supported by
\cite{JungeRennerSutterWildeWinter2018,SutterBertaTomamichel2017}.
These citations should not be used to claim dimension-independent
distance to an exact Markov state, which is a different and
generally false conclusion.

\subsection{Application sources}%H4

Holevo's paper \cite{Holevo1973} supports the accessible-information
bound. Equality through commutativity is naturally paired with the
no-broadcasting theorem \cite{BarnumCavesFuchsJozsaSchumacher1996}.
Schumacher -Nielsen and Knill-Laflamme
\cite{SchumacherNielsen1996,KnillLaflamme1997} support the entropic
and algebraic formulations of exact error correction, while
Barnum-Knill \cite{BarnumKnill2002} supports the near-optimal
transpose-channel discussion.

Christandl-Winter \cite{ChristandlWinter2004} introduced squashed
entanglement and established its basic structural properties.
Faithfulness requires the later quantitative work
\cite{BrandaoChristandlYard2011,LiWinter2014}. The distinction
matters: exact Markov structure proves that an attained zero
extension has a separable marginal, whereas faithfulness controls an
infimum over extensions.

% ------------------------------------------------------------------------

\subsection*{Acknowledgment}
We would like to thank Zhenzhen Fang for her assistance with the writing during the preparation of the manuscript.

% ------------------------------------------------------------------------

\begin{thebibliography}{}

\bibitem{ArakiLieb1970}
H.~Araki and E.~H.~Lieb, \emph{Entropy inequalities}, Comm. Math.
Phys.~\href{https://doi.org/10.1007/BF01646092}{\textbf{18}(1970), no.2, 160-170.}

\bibitem{Audenaert2007}
K.~M.~R.~Audenaert, \emph{A sharp Fannes-type inequality for the von
Neumann entropy}, J. Phys. A: Math. Theor. ~\href{https://doi.org/10.1088/1751-8113/40/28/S18}{\textbf{40} (2007), no.28, 8127-8136.}

\bibitem{BebianoLemosProvidencia2005}
N.~Bebiano, R.~Lemos, and J.~da Provid\^encia, \emph{Inequalities for
quantum relative entropy}, Linear Algebra Appl.~\href{https://doi.org/10.1016/j.laa.2004.10.024}{\textbf{401} (2005), 159-172}.

\bibitem{BaoNezamiOoguriStoicaSullyWalter2015}
N.~Bao, S.~Nezami, H.~Ooguri, B.~Stoica, J.~Sully, and M.~Walter,
\emph{The holographic entropy cone}, J. High Energy Phys.~\href{https://doi.org/10.1007/JHEP09(2015)130}{\textbf{09} (2015), 130.}

\bibitem{BarnumCavesFuchsJozsaSchumacher1996}
H.~Barnum, C.~M.~Caves, C.~A.~Fuchs, R.~Jozsa, and B.~Schumacher,
\emph{Noncommuting mixed states cannot be broadcast}, Phys. Rev.
Lett.~\href{https://doi.org/10.1103/PhysRevLett.76.2818}{\textbf{76} (1996), 2818-2821.}

\bibitem{BarnumKnill2002}
H.~Barnum and E.~Knill, \emph{Reversing quantum dynamics with near-optimal
quantum and classical fidelity}, J. Math. Phys.~\href{https://doi.org/10.1063/1.1459754}{\textbf{43} (2002), 2097--2106.}

\bibitem{BoussoFisherLeichenauerWall2016}
R.~Bousso, Z.~Fisher, S.~Leichenauer, and A.~C.~Wall, \emph{Quantum
focusing conjecture}, Phys. Rev. D~ \textbf{93} (2016), 064044;
erratum, Phys. Rev. D~\href{http://dx.doi.org/10.1103/PhysRevD.93.064044}{\textbf{93} (2016), 089902.}

\bibitem{BrandaoChristandlYard2011}
F.G.S.L.~Brand\~ao, M.~Christandl, and J.~Yard, \emph{Faithful squashed
entanglement}, Comm. Math. Phys.~\href{https://doi.org/10.1007/s00220-011-1302-1}{\textbf{306} (2011),
805-830.}

\bibitem{Buscemi2016}
F.~Buscemi, S.~Das, and M.M.~Wilde, Approximate reversibility in the context of entropy gain, information gain, and complete positivity, Phys. Rev. A~\href{https://doi.org/10.1103/PhysRevA.93.062314}{\textbf{93} (2016), 062314.}

\bibitem{CarlenLieb2012}
E.~A.~Carlen and E.~H.~Lieb, \emph{Bounds for entanglement via an
extension of strong subadditivity of entropy}, Lett. Math.
Phys. \href{https://doi.org/10.1007/s11005-012-0565-6}{\textbf{101} (2012), 1-11.}

\bibitem{Casini2008}
H.~Casini, \emph{Relative entropy and the Bekenstein bound,} Class.
Quantum Grav.~\href{https://doi.org/10.1088/0264-9381/25/20/205021}{\textbf{25} (2008), 205021.}

\bibitem{ChristandlWinter2004}
M.~Christandl and A.~Winter, \emph{Squashed entanglement: an additive
entanglement measure}, J. Math. Phys. ~\href{https://doi.org/10.1063/1.1643788}{\textbf{45} (2004),
829-840.}

\bibitem{CorlessGonnetHareJeffreyKnuth1996}
R.~M.~Corless, G.~H.~Gonnet, D.~E.~G.~Hare, D.~J.~Jeffrey, and
D.~E.~Knuth, \emph{On the Lambert $W$ function}, Adv. Comput. Math.~\href{https://doi.org/10.1007/BF02124750}{
\textbf{5} (1996), 329-359.}

\bibitem{Effros2009}
E.~G.~Effros, \emph{A matrix convexity approach to some celebrated quantum
inequalities}, Proc. Natl. Acad. Sci. USA~\href{https://doi.org/10.1073/pnas.0807965106}{\textbf{106} (2009),
1006-1008.}

\bibitem{Fannes1973}
M.~Fannes, \emph{A continuity property of the entropy density for spin
lattice systems}, Comm. Math. Phys.~\href{https://doi.org/10.1007/BF01646490}{\textbf{31} (1973),
291-294.}

\bibitem{FawziRenner2015}
O.~Fawzi and R.~Renner, \emph{Quantum conditional mutual information and
approximate Markov chains}, Comm. Math. Phys.~\href{https://doi.org/10.1007/s00220-015-2466-x}{\textbf{340} (2015), 575--611.}

\bibitem{FuchsVanDeGraaf1999}
C.~A.~Fuchs and J.~van de Graaf, \emph{Cryptographic distinguishability
measures for quantum-mechanical states}, IEEE Trans. Inform.
Theory~\href{https://doi.org/10.1109/18.761271}{\textbf{45} (1999), 1216-1227.}

\bibitem{Golden1965}
S.~Golden, \emph{Lower bounds for the Helmholtz function}, Phys.
Rev.~\href{https://doi.org/10.1103/PhysRev.137.B1127}{\textbf{137} (1965), B1127-B1128.}

\bibitem{HaydenJozsaPetzWinter2004}
P.~Hayden, R.~Jozsa, D.~Petz, and A.~Winter, \emph{Structure of states
which satisfy strong subadditivity of quantum entropy with equality},
Comm. Math. Phys.~\href{https://doi.org/10.1007/s00220-004-1049-z}{\textbf{246} (2004), 359-374.}

\bibitem{Holevo1973}
A.~S.~Holevo, \emph{Bounds for the quantity of information transmitted by a
quantum communication channel}, Probl. Inf. Transm.~\href{https://www.mathnet.ru/eng/ppi903}{\textbf{9} (1973), 177-183.}

\bibitem{JungeRennerSutterWildeWinter2018}
M.~Junge, R.~Renner, D.~Sutter, M.~M.~Wilde, and A.~Winter, \emph{Universal recovery maps and approximate sufficiency of quantum
relative entropy}, Ann. Henri Poincar\'e~\href{https://doi.org/10.1007/s00023-018-0716-0}{\textbf{19} (2018),
2955-2978.}

\bibitem{KnillLaflamme1997}
E.~Knill and R.~Laflamme, \emph{Theory of quantum error-correcting codes},
Phys. Rev. A~\href{https://doi.org/10.1103/PhysRevA.55.900}{\textbf{55} (1997), 900-911.}

\bibitem{KoashiImoto2002}
M.~Koashi and N.~Imoto, \emph{Operations that do not disturb partially
known quantum states}, Phys. Rev. A~\href{https://doi.org/10.1103/PhysRevA.66.022318}{\textbf{66} (2002),
022318.}

\bibitem{LanfordRobinson1968}
O.~E.~Lanford III and D.~W.~Robinson, \emph{Mean entropy of states in
quantum-statistical mechanics}, J. Math. Phys.~\href{https://doi.org/10.1063/1.1664685}{\textbf{9} (1968), 1120-1125.}

\bibitem{LiWinter2014}
K.~Li and A.~Winter, \emph{Relative entropy and squashed entanglement},
Comm. Math. Phys.~\href{https://doi.org/10.1007/s00220-013-1871-2}{\textbf{326} (2014), 63-80.}

\bibitem{Lieb1973}
E.~H.~Lieb, \emph{Convex trace functions and the Wigner--Yanase--Dyson
conjecture}, Adv. Math.~\href{https://doi.org/10.1016/0001-8708(73)90011-X}{\textbf{11} (1973), 267-288.}

\bibitem{LiebRuskai1973JMP}
E.~H.~Lieb and M.~B.~Ruskai, \emph{Proof of the strong subadditivity of
quantum-mechanical entropy}, J. Math. Phys.~\href{https://doi.org/10.1063/1.1666274}{\textbf{14} (1973), 1938--1941.}

\bibitem{LiebRuskai1973PRL}
E.~H.~Lieb and M.~B.~Ruskai, \emph{A fundamental property of
quantum-mechanical entropy}, Phys. Rev. Lett.~\href{https://doi.org/10.1103/PhysRevLett.30.434}{\textbf{30} (1973), 434-436.}

\bibitem{Lindblad1975}
G.~Lindblad, \emph{Completely positive maps and entropy inequalities},
Comm. Math. Phys.~\href{https://doi.org/10.1007/BF01609396}{\textbf{40} (1975), 147-151.}

\bibitem{MakarychevMakarychevRomashchenkoVereshchagin2002}
K.~Makarychev, Y.~Makarychev, A.~Romashchenko, and N.~Vereshchagin,
\emph{A new class of non-Shannon-type inequalities for entropies},
Commun. Inf. Syst.~\href{https://dx.doi.org/10.4310/CIS.2002.v2.n2.a3}{\textbf{2} (2002), 147-166.}

\bibitem{Mezo2022}
I.~Mez\H{o}, \emph{The Lambert $W$ Function: Its Generalizations and
Applications}, CRC Press, Boca Raton,  2022.

\bibitem{MullerHermesReeb2017}
A.~M\"uller-Hermes and D.~Reeb, \emph{Monotonicity of the quantum relative
entropy under positive maps}, Ann. Henri Poincar\'e~\href{https://doi.org/10.1007/s00023-017-0550-9}{
\textbf{18} (2017), 1777-1788.}

\bibitem{NielsenChuang2010}
M.~A.~Nielsen and I.~L.~Chuang, \emph{Quantum Computation and
Quantum Information}, 10th anniversary ed., Cambridge University
Press, Cambridge, 2010.

\bibitem{OhyaPetz2004}
M.~Ohya and D.~Petz, \emph{Quantum Entropy and Its Use}, 2nd ed.,
Springer, Berlin, 2004.

\bibitem{Petz1986}
D.~Petz, \emph{Sufficient subalgebras and the relative entropy of states
of a von Neumann algebra}, Comm. Math. Phys.~\href{https://doi.org/10.1007/BF01212345}{\textbf{105} (1986), 123-131.}

\bibitem{Petz1988}
D.~Petz, \emph{Sufficiency of channels over von Neumann algebras},
Quart. J. Math. Oxford Ser. (2)~\href{https://doi.org/10.1093/qmath/39.1.97}{\textbf{39} (1988), 97-108.}

\bibitem{Petz2003}
D.~Petz, \emph{Monotonicity of quantum relative entropy revisited},
Rev. Math. Phys.~\href{https://doi.org/10.1142/S0129055X03001576}{\textbf{15} (2003), 79-91.}

\bibitem{RobinsonRuelle1967}
D.~W.~Robinson and D.~Ruelle, \emph{Mean entropy of states in classical
statistical mechanics}, Comm. Math. Phys.~\href{https://doi.org/10.1007/BF01646480}{\textbf{5} (1967),
288-300.}

\bibitem{Ruskai2002}
M.~B.~Ruskai, \emph{Inequalities for quantum entropy: a review with
conditions for equality}, J. Math. Phys.~\href{https://doi.org/10.1063/1.1497701}{\textbf{43} (2002),
4358-4375.}

\bibitem{SchumacherNielsen1996}
B.~Schumacher and M.~A.~Nielsen, \emph{Quantum data processing and error
correction}, Phys. Rev. A~\href{https://doi.org/10.1103/PhysRevA.54.2629}{\textbf{54} (1996), 2629-2635.}

\bibitem{Shannon1948}
C.~E.~Shannon, \emph{A mathematical theory of communication}, Bell
System Tech. J.~\href{https://doi.org/10.1002/j.1538-7305.1948.tb01338.x}{\textbf{27} (1948), 379-423 and 623-656.}

\bibitem{Sharma2015}
N. Sharma, {\em More on a trace inequality in quantum information theory}, \href{https://arxiv.org/abs/1512.00226}{arXiv:1512.00226}

\bibitem{Stinespring1955}
W.~F.~Stinespring, \emph{Positive functions on $C^*$-algebras}, Proc.
Amer. Math. Soc.~\href{https://doi.org/10.2307/2032342}{\textbf{6} (1955), 211-216.}

\bibitem{SutterBertaTomamichel2017}
D.~Sutter, M.~Berta, and M.~Tomamichel, \emph{Multivariate trace
inequalities}, Comm. Math. Phys.~\href{https://doi.org/10.1007/s00220-016-2778-5}{\textbf{352} (2017), 37-58.}

\bibitem{Thompson1965}
C.~J.~Thompson, \emph{Inequality with applications in statistical
mechanics}, J. Math. Phys.~\href{https://doi.org/10.1063/1.1704727}{\textbf{6} (1965), 1812-1813.}

\bibitem{Uhlmann1977}
A.~Uhlmann, \emph{Relative entropy and the Wigner-Yanase-Dyson-Lieb
concavity in an interpolation theory}, Comm. Math. Phys.~\href{https://doi.org/10.1007/BF01609834}{
\textbf{54} (1977), 21-32.}

\bibitem{Watrous2018}
J.~Watrous, \emph{The Theory of Quantum Information}, Cambridge
University Press, Cambridge, 2018.

\bibitem{Wehrl1978}
A.~Wehrl, \emph{General properties of entropy}, Rev. Mod. Phys.~\href{https://doi.org/10.1103/RevModPhys.50.221}{\textbf{50} (1978), 221-260.}

\bibitem{Zhang2011}
L. Zhang and J. Wu, \emph{Von Neumann entropy-preserving quantum operations}, Phys. Lett. A~\href{https://doi.org/10.1016/j.physleta.2011.10.008}{\textbf{375} (2011), 4163-4165.}

\bibitem{ZhangWu2012}
L.~Zhang and J.~Wu, \emph{On conjectures of classical and quantum
correlations in bipartite states}, J. Phys. A: Math. Theor.~\href{https://doi.org/10.1088/1751-8113/45/2/025301}{\textbf{45} (2012), 025301.}

\bibitem{Zhang2013}
L.~Zhang, \emph{Conditional mutual information and self-commutator},
Int. J. Theor. Phys.~\href{https://doi.org/10.1007/s10773-013-1505-7}{\textbf{52} (2013), 2112-2117.}

\bibitem{Zhang2014}
L. Zhang and J. Wu, \emph{A lower bound of quantum conditional mutual information}, J. Phys. A: Math. Theor.~\href{https://doi.org/10.1088/1751-8113/47/41/415303}{\textbf{47} (2014), 415303.}

\bibitem{Zhang2016}
 L.~Zhang, \emph{A strengthened monotonicity inequality of quantum relative entropy: A unifying approach via R\'{e}nyi relative entropy}, Lett. Math. Phys.~\href{https://doi.org/10.1007/s11005-016-0833-y}{\textbf{106}(2016), no.4, 557--573 }.

\end{thebibliography}
\end{document}